\documentclass[prd,preprint,showpacs,preprintnumbers,amsmath,amssymb,eqsecnum,nofootinbib,groupedaddress,superscriptaddress]{revtex4-2}

\usepackage{amsfonts,mathrsfs}
\usepackage{bm}
\usepackage{graphicx,color}
\usepackage{hyperref}
\usepackage{ulem}

\begin{document}
\preprint{RUP-26-37}
\title{Causal structure of regular black holes formed by gravitational collapse in asymptotically safe gravity}
\author{Tomohiro Harada}
\email{harada@rikkyo.ac.jp}
\affiliation{Department of Physics, Rikkyo University, Toshima, Tokyo 171-8501, Japan}
\author{Chiang-Mei Chen}
\email{cmchen@phy.ncu.edu.tw}
\affiliation{Department of Physics, National Central University, Zhongli, Taoyuan 320317, Taiwan}
\affiliation{Center for High Energy and High Field Physics (CHiP), National Central University, Zhongli, Taoyuan 320317, Taiwan}
\affiliation{Department of Physics, Rikkyo University, Toshima, Tokyo 171-8501, Japan}
\author{Rituparna Mandal}
\email{drimit.ritu@gmail.com}
\affiliation{Department of Physics, National Central University, Zhongli, Taoyuan 320317, Taiwan}
\begin{abstract}
We investigate regular black hole formation within an effective action framework inspired by asymptotically safe gravity. The spacetime is modeled as a collapsing homogeneous ball smoothly matched to a static exterior, following the Oppenheimer--Snyder construction in Einstein gravity. We introduce a parameter $\alpha$ that controls the renormalization group scale identification and find that scalar polynomial (s.p.) curvature singularities are generically avoided for $\alpha > 1$, with $\alpha = 1$ constituting a marginal case. Focusing on $\alpha \geq 1$, we analyze the causal structure of collapsing Friedmann--Lema\^{i}tre--Robertson--Walker (FLRW) spacetimes with $K \leq 0$ and show that null curvature singularities of non-s.p. type persist over part of the range $\alpha > 1$. We then construct an Oppenheimer--Snyder-like collapse model by smoothly matching the FLRW interior to a static exterior. For $\alpha > 1$ and $K \leq 0$, the collapse produces a completely regular black hole with a de Sitter core. For $\alpha = 1$, the resulting black hole is regular when $K = 0$ but contains a locally naked s.p. curvature singularity when $K < 0$. For $K > 0$, the models generically exhibit periodic oscillations.
\end{abstract}
\date{\today}
\maketitle
\newpage
\tableofcontents
\newpage
\section{Introduction}
General relativity (GR) provides a remarkably successful classical description of gravity, but its prediction of spacetime singularities raises fundamental questions about the limits of that description. Under suitable energy and causal conditions, the singularity theorems establish that gravitational collapse leads to geodesic incompleteness~\cite{Penrose:1964wq, Hawking:1970zqf, Hawking:1973uf, Wald:1984rg}. These theorems do not, by themselves, identify the detailed geometry or curvature behavior of the incomplete boundaries. Nevertheless, explicit collapse solutions demonstrate that physically relevant initial configurations can evolve toward regions in which curvature becomes unbounded. The Oppenheimer--Snyder solution provides a particularly transparent example: a homogeneous dust ball collapses within a Schwarzschild exterior, forming an event horizon and subsequently a spacelike scalar polynomial (s.p.) curvature singularity~\cite{Oppenheimer:1939ue}. Understanding whether quantum gravitational effects can replace this singular endpoint with regular geometry remains an important problem in black hole physics.

A possible framework for addressing this question is asymptotically safe gravity (ASG)~\cite{Weinberg:1980gg, Reuter:1996cp}. Although GR is perturbatively nonrenormalizable, the asymptotic safety scenario proposes that the renormalization group flow approaches a non-Gaussian ultraviolet fixed point. In four dimensions, the dimensionless gravitational and cosmological couplings are $g(k) = k^2 G(k)$ and $\lambda(k) = \Lambda(k)/k^2$, respectively, where $k$ denotes the renormalization group scale. If the fixed point has only finitely many relevant directions, a predictive ultraviolet completion may be possible. A finite nonzero fixed point value of $g(k)$ implies a weakening of the dimensionful gravitational coupling at large $k$. This behavior motivates the expectation that sufficiently strong quantum corrections could alter the high-density evolution responsible for classical collapse singularities. Such an expectation, however, must be tested within a specified effective description; singularity resolution does not follow from the fixed point hypothesis alone.

Quantum-improved black hole geometries offer one approach to investigating these effects. In such constructions, constant gravitational couplings are replaced by running couplings evaluated at a scale associated with the spacetime geometry or matter distribution~\cite{Bonanno:2000ep, Bonanno:2016dyv, Chen:2022xjk, Chen:2023wdg, Chen:2023pcv}. Depending on the implementation, the resulting geometries can exhibit modified horizons and a softened or regular center. However, a static geometry alone does not determine whether it can arise from gravitational collapse. Moreover, the identification of the renormalization group scale and the level at which the running couplings are introduced are additional modeling choices. A dynamical analysis is therefore necessary to determine which parts of a proposed regular geometry are actually formed, how they connect to the collapsing matter, and what causal boundaries remain in the complete spacetime.

An analytically tractable setting is provided by the effective action framework introduced by Markov and Mukhanov~\cite{Markov:1984nw}. In this framework, a density-dependent coupling modifies the contribution of a perfect fluid to the action. The field equations can be expressed as Einstein equations sourced by an effective perfect fluid, whose energy density and pressure differ from their bare counterparts. Bonanno et al.~\cite{Bonanno:2023rzk} applied an ASG-inspired version of this construction to homogeneous dust collapse and determined a static exterior through junction conditions. Related developments include extensions to more general perfect-fluid configurations~\cite{Harada:2025cwd, Hassannejad:2025maw} and investigations of various black hole cores arising from different parameterizations of the gravity--matter
coupling~\cite{Bonanno:2025dry, Panassiti:2025diw}. These studies demonstrate the usefulness of Oppenheimer--Snyder-like matching as a controlled setting to explore quantum-modified collapse, while also revealing the sensitivity of singularity avoidance to the assumed running coupling.

In our previous work~\cite{Harada:2025cwd}, we investigated the density-dependent gravitational coupling
\begin{equation*}
G(\epsilon) = \frac{G_N}{1 + \tilde{\omega} (G_N^2 \epsilon)^\alpha},
\end{equation*}
where $\epsilon$ is the bare energy density, $\tilde{\omega} > 0$ is dimensionless, and $\alpha (> 0)$ parameterizes the high-density suppression of gravity. This family permits a systematic comparison of different scale identifications. For $\alpha > 1$, the effective energy density approaches a finite limit and the effective pressure approaches its negative, allowing a de Sitter-like high-density regime. The marginal case $\alpha = 1$ is qualitatively different: the effective equation-of-state parameter also approaches $-1$, but the effective energy density and pressure diverge logarithmically. Thus, approaching a vacuum-like equation of state is not sufficient to establish curvature regularity. This distinction motivates a closer examination of the spacetime boundaries and of the proper or affine time required to reach them.

The purpose of the present paper is to determine the global causal structures of these collapse models. In particular, bounded scalar polynomial curvature invariants do not exclude a parallelly propagated (p.p.) curvature singularity, at which curvature components measured in a parallelly propagated frame become unbounded~\cite{Wald:1984rg,Clarke:1994cw}. Likewise, an infinite collapse time along comoving timelike geodesics does not establish the completeness of null geodesics, which may reach a future boundary at a finite affine parameter. These distinctions are essential for assessing whether the apparent removal of a classical singularity represents a regular extension, a singularity accessible to a different family of observers, or a curvature divergence postponed to infinite comoving proper time. Penrose diagrams, supplemented by an analysis of curvature and geodesic endpoints, provide an appropriate means of resolving these possibilities.

We first examine collapsing Friedmann--Lema\^itre--Robertson--Walker (FLRW) solutions with a bare equation of state $p = w \epsilon$, focusing on $w > -1/3$ and $\alpha \ge 1$. We distinguish the cases of vanishing, negative, and positive spatial curvature $K$. For $K \le 0$, we identify future timelike and null boundaries and determine when they are regular, s.p. curvature singularities, or p.p. curvature singularities of non-s.p. type. In particular, even for $\alpha > 1$, a non-s.p. null curvature singularity can occur when $1 < \alpha < 1 + 2/[3(1+w)]$. For $\alpha = 1$, the distinction between $K = 0$ and $K < 0$ is crucial: the former exhibits unbounded curvature only in the infinite comoving proper time limit, whereas the latter develops an s.p. curvature singularity in finite proper time. Positively curved interiors instead admit regular oscillatory evolution in the configurations considered here.

We then construct finite collapsing bodies by smoothly matching the FLRW interior to a static, spherically symmetric exterior across a timelike hypersurface comoving with the fluid. Continuity of the induced metric and extrinsic curvature ensures continuity of the areal radius and its relevant derivatives, and hence of the Misner--Sharp mass~\cite{Misner:1964je} and consistently normalized null expansions. This allows trapped regions and trapping horizons~\cite{Hayward:1993wb} to be followed across the matching surface. Importantly, the complete FLRW spacetime and its maximally extended static counterpart are auxiliary geometries: only selected portions enter the matched spacetime. Consequently, singular boundaries present in either auxiliary geometry need not survive the construction. We show that matching excludes the possible future null singularity of the FLRW interior and classify the resulting geometries according to $\alpha$, $K$, and the mass relative to the critical value separating horizonless, extremal, and subextremal exterior configurations.

For $\alpha > 1$ and $K \le 0$, this construction yields regular configurations with de Sitter cores, including black holes when the mass is sufficiently large. Collapse continues for infinite comoving proper time when $K = 0$, whereas the regular center is reached in finite comoving proper time when $K < 0$. The marginal case $\alpha = 1$ again requires care: for $K = 0$, the matched geometry remains regular at every finite comoving proper time but develops unbounded central curvature asymptotically; for $K < 0$, a central timelike curvature singularity forms in finite proper time. We also examine the richer causal structures associated with oscillating positively curved interiors. The analysis concerns the causal geometry of these effective models and does not establish their stability under perturbations (see, e.g., Ref.~\cite{Bonanno:2025bgc} for a recent study of Cauchy horizon stability in regular black holes). Furthermore, the exterior metric is determined by smooth matching rather than derived as a vacuum solution of the same Markov-Mukhanov action, which introduces no quantum corrections in vacuum. Our conclusions should therefore be understood within this specified effective construction, rather than as a general proof of singularity resolution in ASG.

This paper is organized as follows. In Section~\ref{sec:MM}, we review the effective action and examine the high-density behavior associated with the parameterized gravitational coupling. Section~\ref{sec:FLRW} analyzes the FLRW solutions, their curvature properties, and their causal boundaries. Section~\ref{sec:matching} presents the junction conditions and the causal structures of the static exterior geometries. Section~\ref{sec:OSlike} constructs and classifies the matched Oppenheimer--Snyder-like spacetimes, and Section~\ref{sec:conclusion} summarizes our findings. Appendix~\ref{sec:MS} defines the Misner--Sharp mass and horizon velocity, while Appendix~\ref{sec:junction} provides the technical details of the junction conditions. Appendix~\ref{sec:PDFLRW} explains the construction of the FLRW Penrose diagrams, and Appendix~\ref{sec:positiveK} discusses matched models with positively curved interiors.

Throughout this paper, we adopt the sign conventions of Wald~\cite{Wald:1984rg} and use units in which $c = \hbar = 1$, retaining Newton's gravitational constant $G_N$ explicitly.

\section{Effective action and effective matter field \label{sec:MM}}

\subsection{Markov-Mukhanov action}
To discuss the effect of quantum gravity on cosmological expansion in the early universe,
Markov and Mukhanov~\cite{Markov:1984nw} introduced an effective action
\begin{equation}
S = \frac{1}{16 \pi G_{N}} \int d^{4}x \sqrt{-g} \left[ R - 2 \chi(\epsilon) \epsilon \right],
\label{eq:MM_action}
\end{equation}
where $\epsilon$ is the energy density of a perfect fluid and is
assumed to be a function of the conserved number density, i.e., $\epsilon=\epsilon(n)$.
The function $\chi(\epsilon)$ denotes the quantum correction.
If $\chi(\epsilon) = 8 \pi G_{N}$, then we recover an action for the Einstein--perfect-fluid system, where the pressure $p$ of the perfect fluid is determined through
\begin{equation}
p = n \frac{d\epsilon}{dn} - \epsilon.
\end{equation}
We call $\epsilon$ and $p$
the bare energy density and pressure, respectively.
We note that for the equation of state (EOS) $p = w \epsilon$ for the bare perfect fluid,
we have $\epsilon = C n^{1+w}$, where $C$ is a constant.
On the other hand, if we set $\chi(\epsilon)\,\epsilon = 8 \pi G_{N} \,\epsilon_{\rm eff}(n)$, then the derivation proceeds exactly as in the original system, except that $\epsilon$ and $p$ are replaced by their effective counterparts $\epsilon_{\rm eff}$ and $p_{\rm eff}$.
The first law reduces to
\begin{equation}
p_{\rm eff} = n \frac{d\epsilon_{\rm eff}}{dn} -\epsilon_{\rm eff}.
\end{equation} 
This gives the relation between $p_{\rm eff}$ and $\epsilon_{\rm eff}$ parameterized by $n$, i.e., the EOS of the effective fluid. Thus, given a function $\epsilon(n)$, introducing $\chi(\epsilon)$ amounts (from a classical point of view) to modifying the EOS from the original $p = p(\epsilon)$ to an effective relation $p_{\rm eff} = p_{\rm eff}(\epsilon_{\rm eff})$.

The variation with respect to the metric yields
\begin{equation}
G_{\mu\nu} = 8 \pi G_{N} T_{{\rm eff}\mu\nu},
\label{eq:modified_Einstein_eq}
\end{equation} 
where the effective stress-energy tensor is given by 
\begin{eqnarray}
T_{{\rm eff}\mu\nu} =
(\epsilon_{\rm eff} + p_{\rm eff}) u_{\mu} u_{\nu} + p_{\rm eff} g_{\mu\nu}
\label{eq:effective_stress-energy_tensor}
\end{eqnarray}
with the effective matter quantities being
\begin{eqnarray}
8 \pi G_{N} \epsilon_{\rm eff} &=& \chi \epsilon, \label{eq:effective_energy_density} \\ 
8 \pi G_{N} p_{\rm eff} &=& p \frac{d(\chi \epsilon)}{d\epsilon} + \frac{d\chi}{d\epsilon} \epsilon^{2}.
\label{eq:effective_pressure}
\end{eqnarray}
As we can see in Eq.~\eqref{eq:modified_Einstein_eq}, it is not the bare energy density and pressure but the effective ones that source the gravitational fields through the Einstein equation.
The effective gravitational constant $G(\epsilon)$ and the cosmological constant $\Lambda(\epsilon)$ are defined as 
\begin{equation}
8 \pi G_{N} T_{{\rm eff}\mu\nu} = 8 \pi G(\epsilon) \left[ (\epsilon + p) u_{\mu} u_{\nu} + p g_{\mu\nu} \right] -\Lambda(\epsilon) g_{\mu\nu}, 
\label{eq:effective_bare_stress-energy_tensor}
\end{equation}
so that we can find 
\begin{eqnarray}
8 \pi G(\epsilon) = \frac{d(\chi(\epsilon) \epsilon)}{d\epsilon}, ~ \Lambda(\epsilon) = -\frac{d\chi(\epsilon)}{d\epsilon}\epsilon^{2} = 8 \pi G_{N} \epsilon_{\rm eff} - 8 \pi G(\epsilon) \epsilon.
\label{eq:Gepsilon_Lambdaepsilon}
\end{eqnarray}
Conversely, we can uniquely reconstruct $\epsilon_{\rm eff}$ and $p_{\rm eff}$ from $G(\epsilon)$ and $p(\epsilon)$ as
\begin{eqnarray}
8 \pi G_{N} \epsilon_{\rm eff} = 8 \pi \int^{\epsilon}_{0} G(s) ds, ~ 8 \pi G_{N} p_{\rm eff} = 8 \pi G(\epsilon) (\epsilon + p) - 8 \pi G_{N} \epsilon_{\rm eff}.
\label{eq:effective_pressure_1}
\end{eqnarray}
where the integration constant is chosen so that $\epsilon_{\rm eff} = \epsilon$ is recovered in the limit $\epsilon\to 0$ with $G(\epsilon) \to  G_{N}$.
The invariance of the action under infinitesimal coordinate transformations yields the matter conservation law for the effective matter field
\begin{equation}
\nabla_{\mu} T_{\rm eff}^{\mu\nu} = 0.
\label{eq:effective_matter_conservation}
\end{equation}
However, the stress-energy tensor of the bare perfect fluid is not conserved in general, although it is conserved in FLRW spacetimes. For details, see Appendix~A of~\cite{Harada:2025cwd}.

\subsection{Parameterizing the effective gravitational constant}

We introduce dimensionless gravitational and cosmological couplings, $g(k)$ and $\lambda(k)$, where $k$ is the
cutoff frequency beyond which quantum effects are integrated out. ASG requires that, along the renormalization group flow, $(g(k),\lambda(k))$ approach a finite fixed point in the high-frequency limit $k \to \infty$. To implement this feature in the effective action, we have no first-principles derivation of the scale identification, i.e., how to identify $k$ in terms of geometric or other physical quantities.
Despite several proposals, here we parameterize the scale identification following Ref.~\cite{Harada:2025cwd}.
For the FLRW spacetime, we can naturally assume $k = k(\epsilon)$. This is consistent with $G(\epsilon)$ and $\Lambda(\epsilon)$ in the
Markov--Mukhanov action. Noting that $G_{N}^{2}\epsilon$ is dimensionless, we parameterize $G(\epsilon)$ through
\begin{eqnarray}
G(\epsilon) = \frac{G_{N}}{1 + \tilde{\omega} (G_{N}^{2} \epsilon)^{\alpha}},
\label{eq:G_epsilon}
\end{eqnarray}
where $\tilde{\omega}$ is a dimensionless constant. This suggests the approximate relation $k^{2} \propto \epsilon^{\alpha}$, if we assume the Bonanno--Reuter approximate solution to the renormalization group flow used for the Schwarzschild black hole~\cite{Bonanno:2000ep}.
The gravitational coupling adopted by Bonanno et al.~\cite{Bonanno:2023rzk} corresponds to $\alpha = 1$ in this parameterization. Combining this parameterization with the Bonanno--Reuter approximation, we obtain $g(k) := k^{2} G(k) \to g_{*} = \tilde{\omega}^{-1}$ in the ultraviolet limit. Asymptotic safety further requires the dimensionless cosmological coupling $\lambda(k) := k^{-2} \Lambda(k)$ to approach a finite fixed-point value, imposing an additional consistency condition on the present treatment.

Then, Eq.~\eqref{eq:effective_energy_density} immediately implies 
\begin{equation}
G_{N}^{2}\epsilon_{\rm eff}(\epsilon) = \tilde{\omega}^{-1/\alpha} I_{\alpha}(x),
\end{equation}
with 
\begin{equation}
I_{\alpha}(x) = \int_{0}^{x} \frac{d\tilde{x}}{1 + \tilde{x}^{\alpha}};~ x = \tilde{\omega}^{1/\alpha} G_{N}^{2} \epsilon.
\end{equation}
The function $I_{\alpha}(x)$ can be expressed in terms of the Lerch transcendent and reduces to elementary functions for special values of $\alpha$, including $\alpha = 1/2, 1, 2$, and $3$~\cite{Harada:2025cwd}.

In the high-frequency limit, or high-energy-density limit $\epsilon \to \infty$, we find the following results: For $\alpha > 1$, we have $8 \pi G_{N} \epsilon_{\rm eff} \to \Lambda_{*}$ and $8 \pi G_{N} p_{\rm eff} \to -\Lambda_{*}$, 
where 
\begin{equation}
\Lambda_{*} := 8 \pi G_{N}^{-1} \tilde{\omega}^{-1/\alpha} \lim_{x \to \infty} I_{\alpha}(x).
\end{equation}
Thus, the effective perfect fluid asymptotically behaves as a cosmological constant, with the effective EOS parameter $w_{\rm eff}$ approaching
\begin{equation}
w_{\rm eff} := \frac{p_{\rm eff}}{\epsilon_{\rm eff}} \to -1.
\end{equation}
For $\alpha = 1$, on the other hand, the high-energy-density limit $\epsilon \to \infty$ gives
\begin{eqnarray}
G_{N}^{2}\epsilon_{\rm eff} &\approx&  \tilde{\omega}^{-1} \ln(\tilde{\omega} G_{N}^{2} \epsilon), \\
G_{N}^{2} p_{\rm eff} &\approx& - \tilde{\omega}^{-1} \ln(\tilde{\omega} G_{N}^{2} \epsilon).
\end{eqnarray}
Thus, the effective energy density and pressure diverge logarithmically, while their ratio satisfies
\begin{equation}
w_{\rm eff} \to -1. 
\end{equation}
Unlike the case $\alpha > 1$, this limit does not describe a finite effective cosmological constant: although $w_{\rm eff} \to -1$, neither $\epsilon_{\rm eff}$ nor $p_{\rm eff}$ approaches a finite constant.
For $0<\alpha<1$, in the same limit, we have 
\begin{eqnarray}
G_{N}^{2}\epsilon_{\rm eff} &\approx& (1 -\alpha)^{-1} \tilde{\omega}^{-1}(G_{N}^{2} \epsilon)^{1-\alpha}, 
\\
G_{N}^{2} p_{\rm eff} &\approx& [w - (1 + w) \alpha] (1 -\alpha)^{-1} \tilde{\omega}^{-1}(G_{N}^{2} \epsilon)^{1-\alpha}.
\end{eqnarray}
The effective energy density therefore diverges as a power law, as does the effective pressure unless its leading coefficient vanishes. The effective EOS parameter approaches
\begin{equation}
w_{\rm eff} \to w - (1 + w) \alpha.
\end{equation}
Since $0 < \alpha < 1$, this limiting value equals $-1$ only if $w = -1$.

\begin{figure}
\begin{center}
\begin{tabular}{cc}
\includegraphics[width=0.4\textwidth]{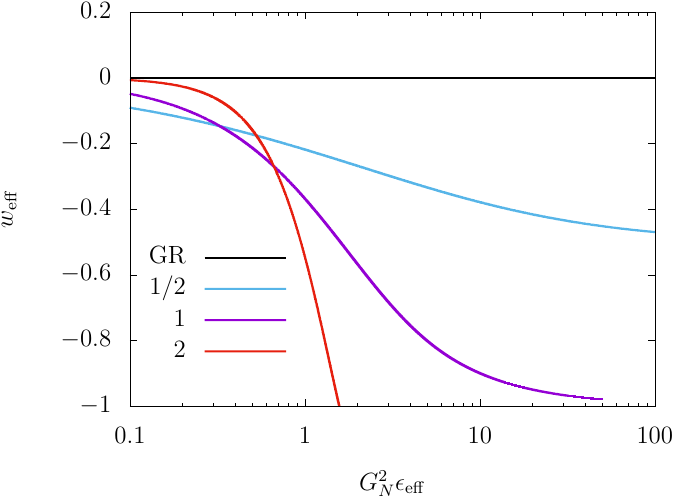}
\end{tabular}
\end{center}
\caption{Effective EOS parameter for $w = 0$. 
The ASG results are denoted by colored lines labeled with the values of $\alpha$.
\label{fg:weff}}
\end{figure}

Figures~1 and~2 in Ref.~\cite{Harada:2025cwd} show the functions $G_{\rm eff}(\epsilon)$, $\Lambda(\epsilon)$, $\epsilon_{\rm eff}(\epsilon)$ and $p_{\rm eff}(\epsilon)$ for different values of $\alpha$.
Figure~\ref{fg:weff} shows $w_{\rm eff}$ as a function of
$\epsilon_{\rm eff}$
for the bare dust ($w = 0$) fluid for ASG with $\alpha = 1/2, 1, 2$.
The qualitative behavior for large $\epsilon_{\rm eff}$ is not sensitive to the bare EOS parameter $w$. This figure provides a key for constructing the Penrose diagrams in ASG.

\section{Causal structure of the FLRW spacetime \label{sec:FLRW}}

\subsection{FLRW solutions}

The FLRW spacetime not only offers an approximation to our expanding universe but is also used as the interior of the Oppenheimer--Snyder-like collapse model.
The line element of the FLRW spacetime can be written as
\begin{equation}
ds^{2} = - d\tau^{2} + a^{2}(\tau)\left[ d\chi^{2} + \Sigma_{K}^{2}(\chi) d\Omega^{2} \right],
\label{eq:FLRW}
\end{equation}
where $d\Omega^{2}=d\theta^{2}+\sin^{2}\theta d\phi^{2}$ is the metric on the unit sphere, $K$ is the spatial curvature and 
\begin{equation}
\Sigma_{K}(\chi) := \begin{cases}
\chi & (K = 0)  
\\
\displaystyle\frac{1}{\sqrt{K}} \sin(\sqrt{K} \chi) & (K > 0). 
\\
\displaystyle\frac{1}{\sqrt{-K}} \sinh(\sqrt{-K} \chi) & (K < 0)
\end{cases}
\label{eq:FLRW_metric'} 
\end{equation}
The $(00)$ component of Eq.~\eqref{eq:modified_Einstein_eq} or the Hamiltonian constraint in ASG implies
\begin{equation}
\dot{a}^{2} + V(a) + K = 0,
\end{equation}
where $V(a)$ is the effective potential given by 
\begin{equation}
V(a) := - \frac{8\pi}{3} G_{N} a^{2} \epsilon_{\rm eff}(a).
\end{equation}
Conservation of the effective matter field and of the number density gives
\begin{equation}
d(a^{3} \epsilon_{\rm eff}) = -3 p_{\rm eff} a^{2} \, da
\end{equation}
and
\begin{equation}
d(a^{3} n) = 0,
\label{eq:number_conservation_FLRW}
\end{equation}
respectively.
In the remainder of this paper, we focus on the case where the bare EOS is given by
\begin{equation}
p = w \epsilon, 
\end{equation}
where the parameter $w$ is constant. 
In this case, the bare energy density is calculated to give
\begin{equation}
\epsilon = C n^{(1+w)} = C' a^{-3 (1+w)},
\end{equation}
where $C'$ is a constant of integration. 
We assume $\epsilon > 0$ and $w > -1/3$ for simplicity, i.e., the strong energy condition for the 
bare perfect fluid.

The dynamics of FLRW spacetimes in ASG depends crucially on $\alpha$. A detailed analysis is presented in Ref.~\cite{Harada:2025cwd}; here, we provide a qualitative overview based on the effective potentials shown in Fig.~3 of that reference. We assume that the FLRW region is initially collapsing. In GR, the collapse proceeds to $a = 0$, producing a scalar polynomial (s.p.) curvature singularity at every comoving radius $\chi$. This behavior follows from the strictly increasing effective potential $V(a)$, which tends to $-\infty$ as $a \to 0$.

In ASG, the outcome can differ substantially. For $\alpha \ge 1$, the effective potential satisfies $V(a) \to 0$ as $a \to 0$, and collapse proceeds towards $a = 0$ for $K \le 0$. For $\alpha > 1$, however, no s.p. curvature singularity develops in this limit, as shown in Section~\ref{sec:MM}. The marginal case $\alpha = 1$ requires separate consideration. For $K < 0$, an s.p. curvature singularity forms in finite proper time at every $\chi$. For $K = 0$, the curvature also diverges, but only asymptotically as the proper time tends to infinity; thus, the divergence is postponed indefinitely rather than removed.

For $0 < \alpha < 1$, s.p. curvature singularities persist when $K \le 0$. For $K > 0$, collapse generally undergoes a bounce when $\alpha \ge 1$, whereas this behavior is not generic for $0 < \alpha < 1$. Since $K$ is specified by the initial conditions of the collapsing perfect fluid, a robust mechanism for singularity avoidance should operate independently of its value. In this respect, only $\alpha > 1$ avoids s.p. curvature singularities associated with $a = 0$ for all $K$ and $\chi$. Hereafter, we restrict our attention to $\alpha \ge 1$.

\subsection{Spacetime diagrams}

We first depict the spacetime and its trapped regions in the $(\tau,\chi)$ plane. For this purpose, the horizon velocity introduced by Helou et al.~\cite{Helou:2016xyu} is particularly useful, as the trapped regions and trapping horizons extend continuously across the smooth matching surface, as we show below. The horizon velocity $v_H$ describes the radial motion of a trapping horizon relative to the comoving fluid observers, expressed in terms of their proper distance and proper time. For an FLRW spacetime in ASG, it takes the simple form
\begin{equation}
v_{H} = \varsigma_{H} \varsigma_{\Sigma_{K}'} \frac{1 + 3 w_{\rm eff}}{2},
\label{eq:vH}
\end{equation}
where $\varsigma_{H}$ and $\varsigma_{\Sigma_{K}'}$ are 
the signs of $H = \dot{a}/a$ and $\Sigma_{K}'$, respectively. 

A trapping horizon is null, spacelike, or timelike when $|v_H| = 1$, $|v_H| > 1$, or $|v_H| < 1$, respectively. Relative to the comoving observers, it moves towards increasing $\chi$ when $v_H > 0$, towards decreasing $\chi$ when $v_H < 0$, and remains comoving when $v_H = 0$. Precise definitions of trapped regions, trapping horizons, and the horizon velocity, together with the derivation of Eq.~\eqref{eq:vH}, are provided in Appendix~\ref{sec:MS}.

Figure~\ref{fg:FLRW_interior_ASG} shows the spacetime diagrams in the $(\tau,\chi)$ plane, together with the trapped regions, for $\alpha \ge 1$. For $K = 0$, collapse continues to $a = 0$ in infinite proper time; for $K < 0$, collapse reaches $a = 0$ at a finite proper time $\tau = \tau_{s}$; and for $K > 0$, collapse bounces and undergoes periodic oscillations.
The red regions correspond to future trapped regions, where both ingoing and outgoing null expansions are negative, while the blue regions correspond to past trapped regions, where both null expansions are positive. The boundaries of the trapped regions correspond to trapping horizons on which either null expansion vanishes.
Vertical lines labeled F1--F3, N1--N3, and P1--P7 denote selected comoving geodesics for $K = 0$, $K < 0$, and $K > 0$, respectively.

\begin{figure}[htbp]
\begin{center}
\begin{tabular}{ccc}

(a)\includegraphics[width=0.25\textwidth]{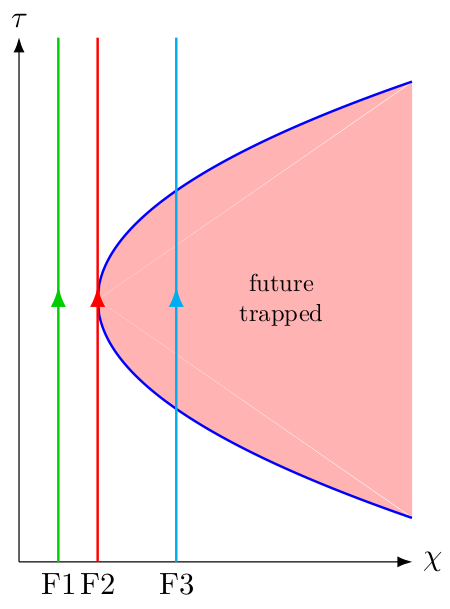}
& 
(b)\includegraphics[width=0.25\textwidth]{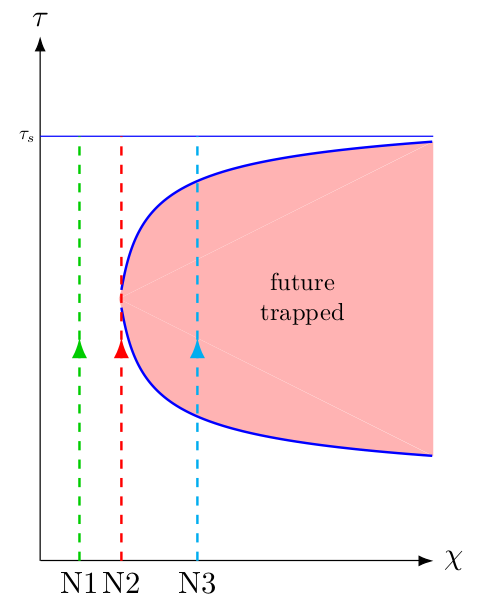}
& 
(c)\includegraphics[width=0.25\textwidth]{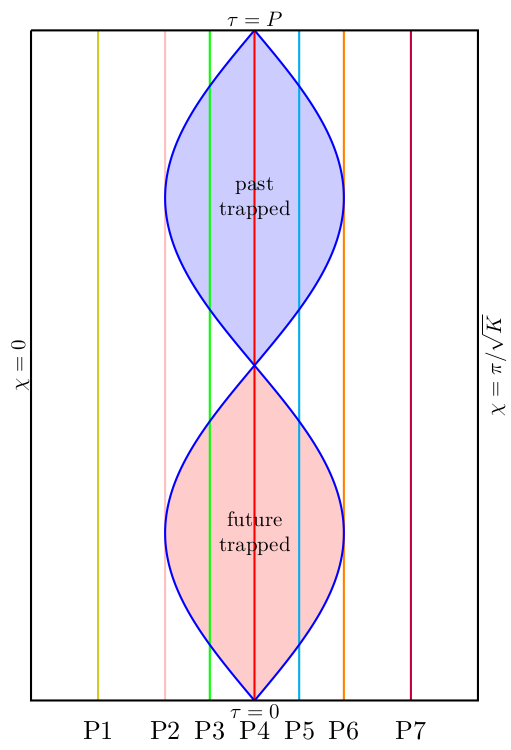}

\end{tabular}
\end{center}
\caption{
Spacetime diagrams in the $(\tau,\chi)$ plane for FLRW spacetimes in ASG with $\alpha \ge 1$: (a) $K = 0$, (b) $K < 0$, and (c) $K > 0$. Selected comoving geodesics with constant $\chi$ are shown as colored lines labeled F1-F3, N1-N3, and P1-P7, respectively. The red and blue shaded regions indicate future trapped and past trapped regions, respectively.
\label{fg:FLRW_interior_ASG}}
\end{figure}

\subsection{Penrose diagrams}

\begin{figure}[htbp]
\begin{center}
\includegraphics[width=0.5\textwidth]{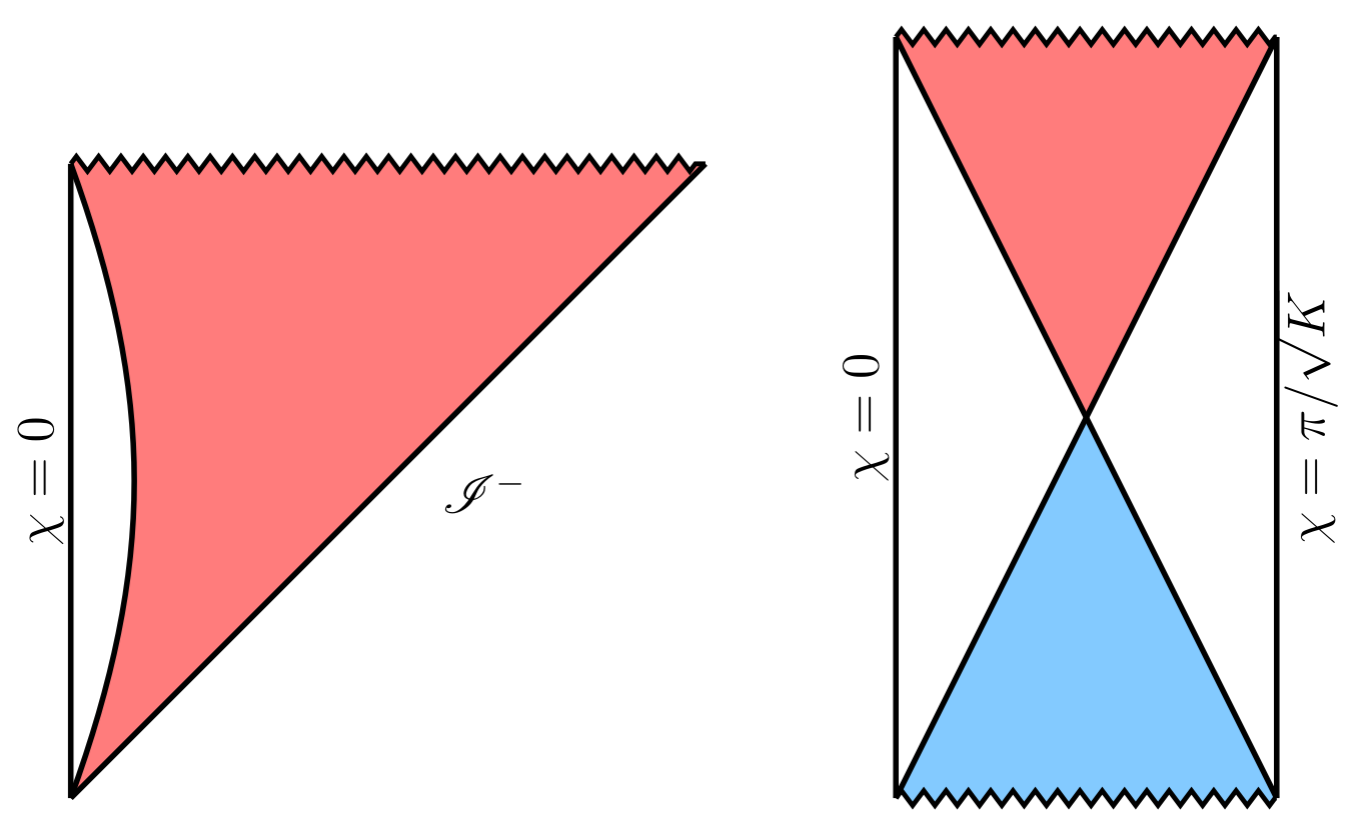}
\end{center}
\caption{Penrose diagrams of the FLRW spacetime with dust in GR for $K \le 0$ (left) and $K > 0$ (right). The red and blue regions correspond to future and past trapped regions.
\label{fg:FLRWGR}}
\end{figure}

For comparison, Fig.~\ref{fg:FLRWGR} presents the Penrose diagrams of dust-filled FLRW spacetimes in GR. Although we focus primarily on collapsing solutions, the corresponding expanding solutions follow by time reversal. For $K \le 0$, the expanding solutions have a spacelike big bang singularity and future null infinity, while their collapsing counterparts have past null infinity and a spacelike big crunch singularity. For $K > 0$, the spacetime contains both spacelike big bang and big crunch singularities.

We next present the Penrose diagrams of FLRW spacetimes in ASG for $\alpha \ge 1$, with the detailed analysis provided in Appendix~\ref{sec:PDFLRW}. Their future boundaries differ substantially from those of their GR counterparts.
For $\alpha > 1$, the boundary at $\tau = \infty$ with $0 < \chi < \infty$ corresponds to timelike infinity for $K = 0$, whereas for $K < 0$ it is reached in finite proper time and is regular. The future null boundary at $\eta = \chi = \infty$ is a parallelly propagated (p.p.) curvature singularity, where $\eta$ is the conformal time defined by $d\eta=d\tau/a$, although not a scalar polynomial (s.p.) curvature singularity, for $1 < \alpha < 1 + 2/[3(1+w)]$. For $\alpha \ge 1 + 2/[3(1+w)]$, this null boundary is reached at a finite affine parameter and is regular. Thus, although $\alpha > 1$ suffices to avoid s.p. curvature singularities, avoiding p.p. curvature singularities at this null boundary requires the stronger condition $\alpha \ge 1 + 2/[3(1+w)]$.
For $\alpha = 1$, the boundary at $\tau = \infty$ with $0 < \chi < \infty$ corresponds to timelike infinity for $K = 0$. For $K < 0$, however, an s.p. curvature singularity occurs at $\tau = \tau_s$ with $0 < \chi < \infty$. Moreover, the future null boundary at $\eta = \chi = \infty$ is an s.p. curvature singularity for both $K = 0$ and $K < 0$. Hence, s.p. curvature singularities generally are not avoided in this marginal case.

\begin{figure}[htbp]
\begin{center}
\begin{tabular}{ccc}		\includegraphics[width=0.2\textwidth]{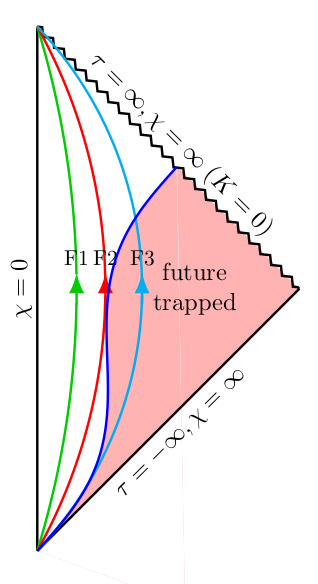}
&		\includegraphics[width=0.2\textwidth]{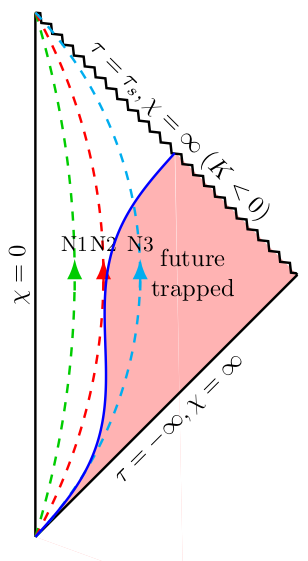}
&
\includegraphics[width=0.25\textwidth]{figure/PD_interior_Kp_R.png}
\end{tabular}
\end{center}
\caption{Penrose diagrams of FLRW spacetimes in ASG: $K = 0$ and $1 \le \alpha < 1 + 2/[3(1+w)]$ (left), $K < 0$ and $1 \le \alpha < 1 + 2/[3(1+w)]$ (middle), and $K > 0$ and $\alpha \ge 1$ (right). The top vertex corresponds to timelike infinity for $K = 0$, to an s.p. curvature singularity for $K < 0$ with $\alpha = 1$, and to a finite, extendible boundary for $K < 0$ with $\alpha > 1$. The future null boundary is a p.p. curvature singularity for $K \le 0$ and $1 \le \alpha < 1 + 2/[3(1+w)]$.
\label{fg:FLRWASG}}
\end{figure}

\section{Matching to the exterior region \label{sec:matching}}

\subsection{Matching conditions}
The Oppenheimer--Snyder model is constructed by imposing continuity of the first and second fundamental forms across the matching hypersurface. We adopt the same junction conditions in the present ASG framework. Specifically, we match an interior spacetime region ${\cal M}^{-}$ to an exterior region ${\cal M}^{+}$ across a timelike hypersurface $\Sigma$, requiring the induced metric $h_{ab}$ and extrinsic curvature $K_{ab}$ to agree on both sides.

Following the Oppenheimer--Snyder construction, we take the interior to be an FLRW spacetime and the matching hypersurface to be comoving with the fluid, $\chi=\chi_b=\mathrm{const}$. The exterior is assumed to be static and spherically symmetric, with metric
\begin{eqnarray}
ds^{2} &=& - f(r) dt^{2} + \frac{1}{f(r)} dr^{2} + r^{2} d\Omega^{2} \nonumber \\
&=& - f(r) dv_{\pm}^{2} \pm 2 dv_{\pm} dr + r^{2} d\Omega^{2}.
\label{eq:exterior_metric} 
\end{eqnarray}
Although this is not the most general static, spherically symmetric metric, it admits a large class of black hole spacetimes, including the Reissner-Nordstr\"om-de Sitter solution.  

The first junction condition ensures continuity of the areal radius $R$ and its tangential derivative $u^{\mu} \nabla_{\mu} R$, where $u^{\mu}$ is the four-velocity of the comoving geodesics generating $\Sigma$. The second junction condition ensures continuity of the normal derivative $n^{\mu} \nabla_{\mu} R$, where $n^{\mu}$ is the unit normal to $\Sigma$, chosen with a consistent orientation on both sides. Together, these conditions imply continuity of the outgoing and ingoing null expansions, $\theta_{+}$ and $\theta_{-}$, with a consistent normalization, and hence of the Misner--Sharp mass $M$. Consequently, trapping horizons and trapped regions extend continuously across the matching hypersurface. These properties are essential for constructing the Penrose diagrams of the matched spacetime by joining those of the FLRW interior and the static exterior. A detailed discussion of the matching conditions is provided in Appendix~\ref{sec:junction}.

The resulting metric function $f(r)$ for the exterior region is given by~\cite{Harada:2025cwd}
\begin{eqnarray}
f(r) &=& 1 - \frac{2 G_{N} m(r)}{r}, \label{eq:fr}
\\
m(r) &=& \frac{4\pi}{3} r^{3} \epsilon_{\rm eff} \left( \frac{r}{\chi_{b}} \right) = \frac{4\pi}{3} r^{3} \tilde{\omega}^{-1/\alpha} G_{N}^{-2} I_{\alpha} \left( \frac{\tilde{\omega}^{1/\alpha} G_{N}^{2} M}{\frac{4\pi}{3} r^{3}} \right), \label{eq:mr}
\end{eqnarray}
where we choose $w = 0$ for simplicity. Figure~6 of~\cite{Harada:2025cwd} shows the shapes of $f(r)$ for different values of $M$ and $\alpha$. This spacetime is asymptotically flat, with $M$ being the ADM mass. For $w > 0$, the following discussion applies similarly, except that the ADM mass vanishes.

\subsection{Causal structure of the exterior spacetime}

The static exterior metric is given by Eqs.~\eqref{eq:fr} and~\eqref{eq:mr}. As shown in Ref.~\cite{Harada:2025cwd}, there exists a critical mass $M_c \simeq (\tilde{\omega}^{1/\alpha} G_N^{-1})^{1/2}$ that determines the horizon structure. For $0 < M < M_c$, $f(r)$ has no positive zeros; for $M = M_c$, it has a double zero at $r = r_e > 0$; and for $M > M_c$, it has two distinct positive zeros at $r = r_{\pm}$, with $0 < r_- < r_+$. These zeros locate the Killing horizons. The center of spherical symmetry is a regular de Sitter core for $\alpha > 1$, but an s.p. curvature singularity for $\alpha = 1$.

\subsubsection{$\alpha > 1$}

\begin{figure}
\begin{center}
\begin{tabular}{ccc}
\includegraphics[width=0.3\textwidth]{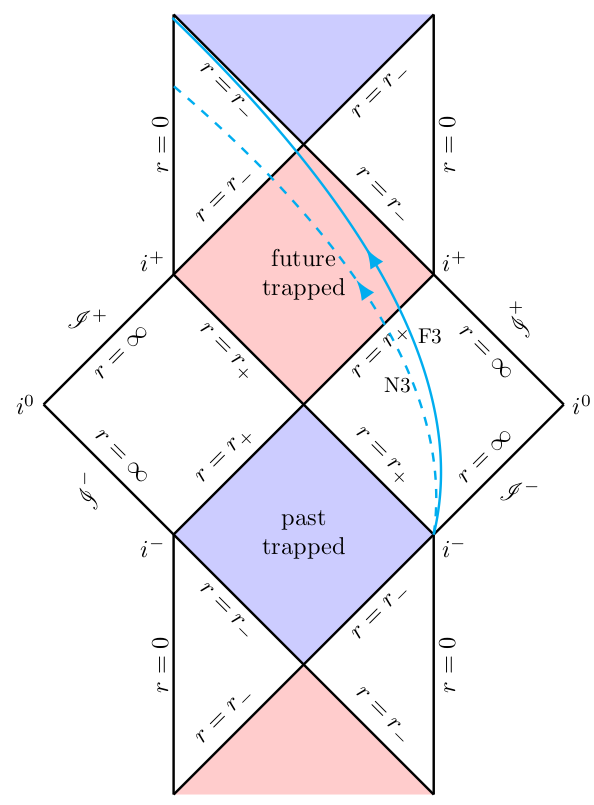}
& 
\includegraphics[width=0.25\textwidth]{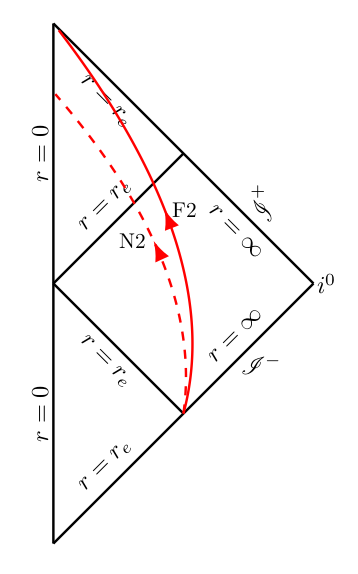}
&
\includegraphics[width=0.2\textwidth]{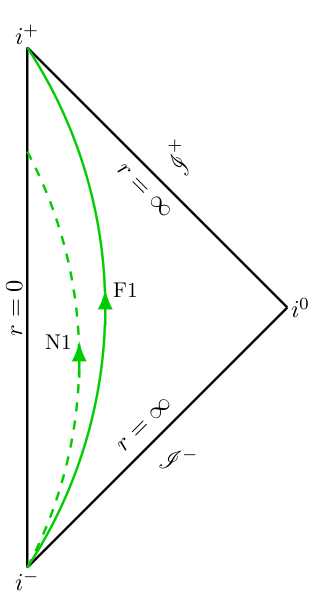}
\end{tabular}
\end{center}
\caption{Penrose diagrams of the maximally extended spacetimes of the exterior regions for $\alpha > 1$: $M > M_{c}$ (left), $M = M_{c}$ (middle), and $0 < M < M_{c}$ (right) together with boundary surfaces for $K = 0$ (solid line) and $K < 0$ (dashed line).
\label{fg:PD_exterior_K0n_ag1}}
\end{figure}

The maximally extended exterior spacetime is regular only for $\alpha > 1$. It describes a regular subextremal black hole for $M > M_c$, a regular extremal black hole for $M = M_c$, and a gravastar for $0 < M < M_c$. The corresponding Penrose diagrams are shown in Fig.~\ref{fg:PD_exterior_K0n_ag1}. Their causal structures are analogous to those of the corresponding Reissner–Nordstr\"om spacetimes, with the timelike singularity replaced by a regular center.

We also show the trajectories of the matching hypersurfaces when the exterior is joined to an FLRW interior. The solid curves F1--F3 and dashed curves N1--N3 correspond to comoving geodesics in the FLRW interior with $K = 0$ and $K < 0$, respectively. Their labels are consistent with those in Figs.~\ref{fg:FLRW_interior_ASG} and~\ref{fg:FLRWASG}.

\subsubsection{$\alpha = 1$}

\begin{figure}
\begin{center}
\begin{tabular}{ccc}
\includegraphics[width=0.3\textwidth]{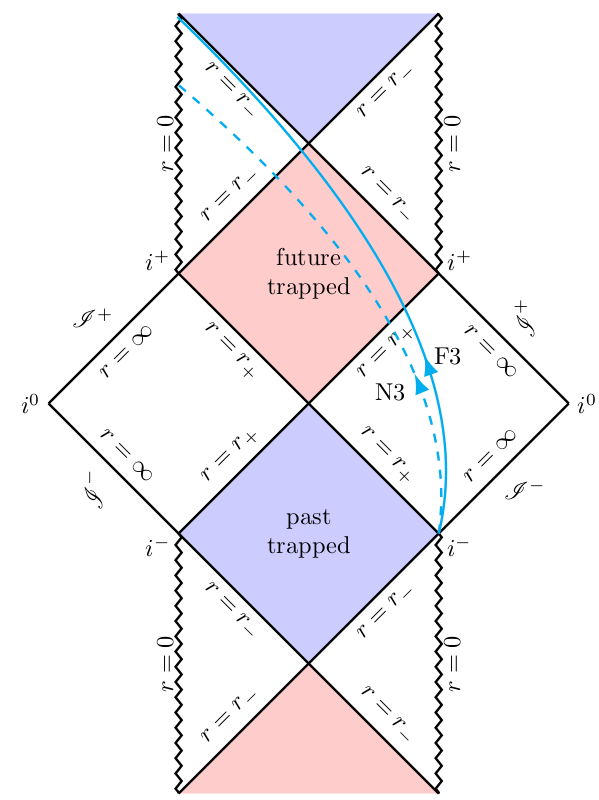}
& 
\includegraphics[width=0.25\textwidth]{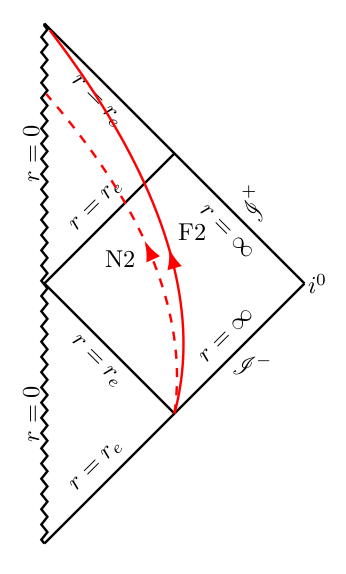}
&
\includegraphics[width=0.2\textwidth]{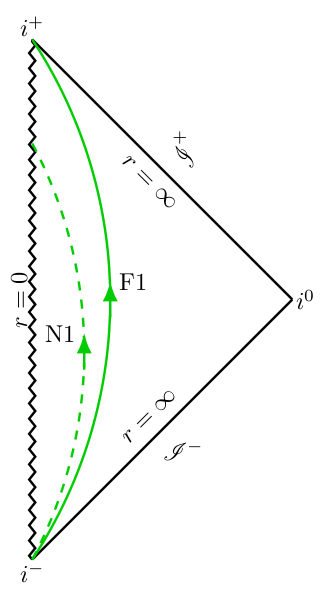}
\end{tabular}
\end{center}
\caption{Same as Fig.~\ref{fg:PD_exterior_K0n_ag1} but for $\alpha = 1$.\label{fg:PD_exterior_K0n_a1}}
\end{figure}

For $\alpha = 1$, the Killing horizon structure and asymptotic boundaries are the same as those for $\alpha > 1$, but the center of spherical symmetry, $r = 0$, is a timelike s.p. curvature singularity. Accordingly, the maximally extended spacetime contains a locally naked singularity behind subextremal horizons for $M > M_c$, a locally naked singularity behind an extremal horizon for $M = M_c$, and a globally naked singularity for $0 < M < M_c$. The corresponding Penrose diagrams are shown in Fig.~\ref{fg:PD_exterior_K0n_a1}.

These causal structures indicate a failure of global predictability. For $M \ge M_c$, the singularity is hidden from the asymptotic region by an event horizon. For $0 < M < M_c$, it is globally naked, but the absence of a regular partial Cauchy surface means that this spacetime does not directly provide a counterexample to weak cosmic censorship formulated for regular initial data.

\section{Causal structure of the Oppenheimer--Snyder-like model \label{sec:OSlike}}

\begin{figure}
\begin{center}
\begin{tabular}{cc}
(a)\includegraphics[width=0.2\textwidth]{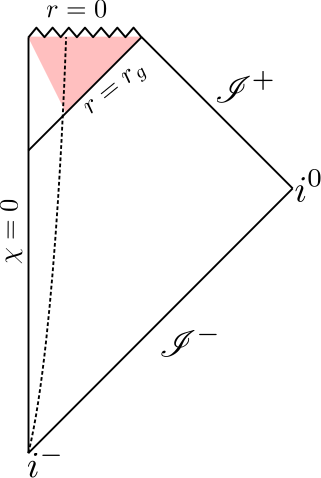}
& 
(b)\includegraphics[width=0.25\textwidth]{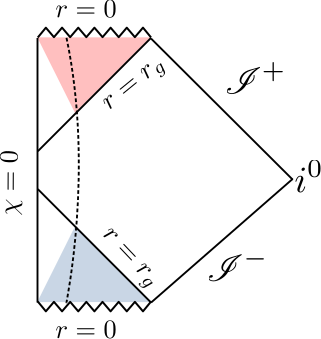}
\end{tabular}
\end{center}
\caption{Penrose diagrams of the Oppenheimer--Snyder solutions in GR for (a) $K\le 0$ and (b) $K>0$. The dashed lines denote the junction surfaces.
\label{fg:PD_OS_GR}}
\end{figure}

For comparison, we first recall the causal structure of the Oppenheimer--Snyder solutions in GR. These solutions are constructed by matching an FLRW dust interior to a Schwarzschild exterior across a timelike hypersurface comoving with the dust. The corresponding Penrose diagrams are shown in Fig.~\ref{fg:PD_OS_GR} for (a) $K \le 0$ and (b) $K > 0$. During collapse, an event horizon forms, shielding the spacelike s.p. curvature singularity that constitutes the future boundary of the spacetime. The resulting spacetime is globally hyperbolic, with the singularity hidden from future null infinity, and is therefore consistent with both strong and weak cosmic censorship hypotheses.

In Section~\ref{sec:FLRW}, we showed that FLRW spacetimes in ASG can contain curvature singularities for both $\alpha = 1$ and certain ranges of $\alpha > 1$. In Section~\ref{sec:matching}, we further showed that the maximally extended exterior spacetimes are singular for $\alpha = 1$ but regular for $\alpha > 1$. In constructing Oppenheimer--Snyder-like collapse models, however, some or all of these singularities may lie outside the regions retained in the matching procedure and thus be absent from the resulting spacetime. In this section, we construct the Penrose diagrams of the matched spacetimes and analyze their causal structures separately for cases A ($\alpha > 1$ and $K \le 0$), B ($\alpha = 1$ and $K = 0$), and C ($\alpha = 1$ and $K < 0$).

\subsection{$\alpha > 1$ and $K \le 0$}

\begin{figure}
\begin{center}
\begin{tabular}{ccc}
(a)\includegraphics[width=0.23\textwidth]{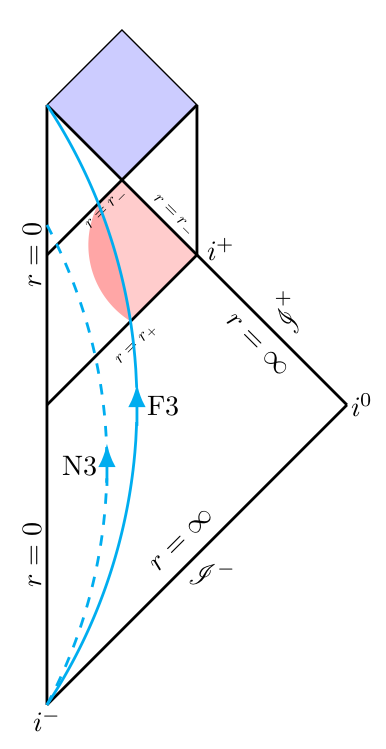}
& 
(b)\includegraphics[width=0.2\textwidth]{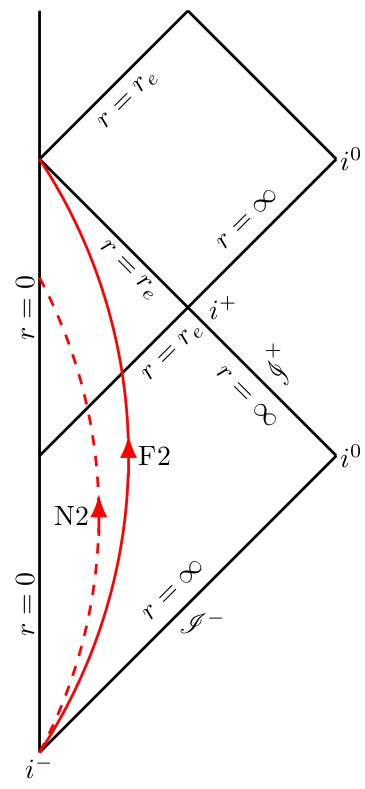}
&
(c)\includegraphics[width=0.22\textwidth]{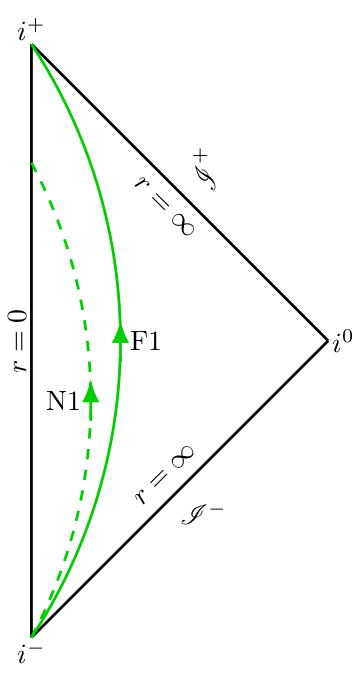}
\end{tabular}
\end{center}
\caption{Penrose diagrams of the Oppenheimer--Snyder-like spacetimes in ASG for cases A ($\alpha > 1$ and $K \le 0$) and B ($\alpha = 1$ and $K = 0$) for (a) $M > M_{c}$, (b) $M = M_{c}$, and (c) $0 < M < M_{c}$. $r = 0$ is a regular center. The solid and dashed lines correspond to the junction surfaces for $K = 0$ and $K < 0$, respectively.
\label{fg:RBH_formation_ag1}}
\end{figure}

In this case, the centers $\chi = 0$ and $r = 0$ are regular in the interior and exterior regions, respectively. Any future null curvature singularity of the FLRW spacetime lies outside the interior region retained in the matching procedure. The resulting spacetime is therefore free of p.p. curvature singularities.
The interior dynamics differ between $K = 0$ and $K < 0$. For $K = 0$, the scale factor approaches zero only after infinite proper time along every comoving geodesic, whereas for $K < 0$, it reaches zero in finite proper time. The exterior contains two, one, or no Killing horizons for $M > M_c$, $M = M_c$, or $0 < M < M_c$, respectively. The corresponding causal structures are shown in Fig.~\ref{fg:RBH_formation_ag1} for (a) $M > M_c$, (b) $M = M_c$, and (c) $0 < M < M_c$. In each panel, the solid curves F1--F3 and dashed curves N1--N3 represent the matching hypersurfaces for $K = 0$ and $K < 0$, respectively.

For $K = 0$, the spacetime describes collapse continuing for infinite proper time towards a subextremal regular black hole, an extremal regular black hole, or a gravastar for $M > M_c$, $M = M_c$, or $0 < M < M_c$, respectively. For $K < 0$, collapse reaches the regular center in finite proper time, yielding a subextremal regular black hole, an extremal regular black hole, or a gravastar in the corresponding mass ranges. All of these regular black holes and gravastars possess a de Sitter core.

\subsection{$\alpha = 1$ and $K = 0$}

This marginal case requires particular care. For $\alpha = 1$, the maximally extended exterior spacetime contains a timelike s.p. curvature singularity at $r = 0$. The interior, however, is described by a collapsing spatially flat FLRW solution in which collapse continues for infinite proper time along every comoving worldline, while scalar polynomial curvature invariants grow without bound. The singular center of the exterior is excluded by the matching procedure.
The resulting Penrose diagrams have the same causal structure as those shown in Fig.~\ref{fg:RBH_formation_ag1}, with the matching hypersurfaces labeled F3, F2, and F1 for $M > M_c$, $M = M_c$, and $0 < M < M_c$, respectively. The matched spacetimes therefore describe eternal collapse towards a subextremal black hole, an extremal black hole, or a horizonless stellar configuration in the corresponding mass ranges. These configurations remain regular at every finite comoving proper time but do not possess a de Sitter core: their central scalar polynomial curvature invariants diverge only in the infinite-proper-time limit.

\subsection{$\alpha = 1$ and $K < 0$}

\begin{figure}
\begin{center}
\begin{tabular}{ccc}
\includegraphics[width=0.22\textwidth]{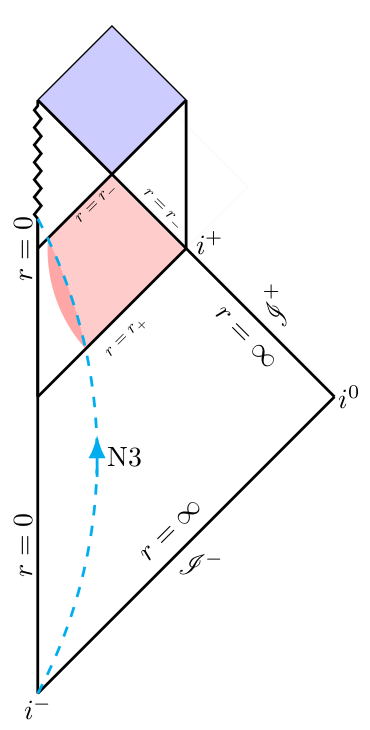}
& 
\includegraphics[width=0.2\textwidth]{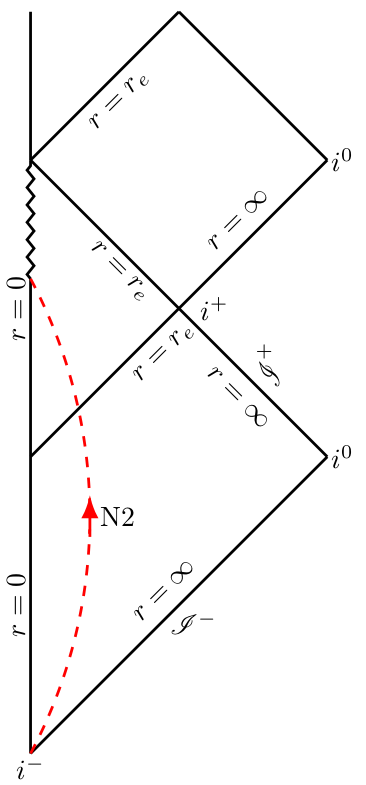}
& 
\includegraphics[width=0.23\textwidth]{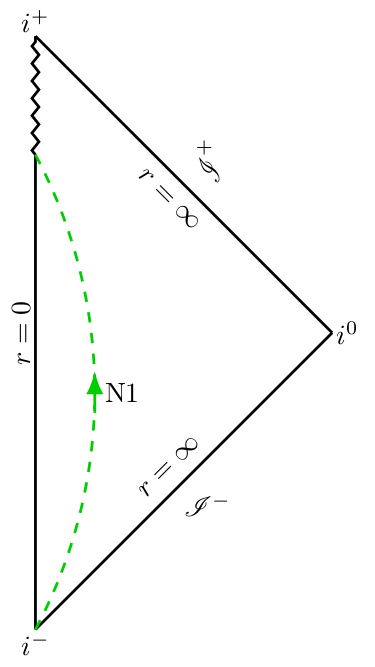}
\end{tabular}
\end{center}
\caption{Same as Fig.~\ref{fg:RBH_formation_ag1} but for case C ($\alpha = 1$ and $K < 0$). The regular center $r = 0$ becomes a timelike s.p. curvature singularity after collapse in this case.
\label{fg:RBH_formation_a1}}
\end{figure}

In this case, the maximally extended exterior spacetime contains a timelike s.p. curvature singularity at $r = 0$, while the interior develops an s.p. curvature singularity in finite proper time along the comoving geodesics. Consequently, the central timelike singularity becomes exposed after a finite proper time.
The resulting Penrose diagrams are shown in Fig.~\ref{fg:RBH_formation_a1} for (a) $M > M_c$, (b) $M = M_c$, and (c) $0 < M < M_c$. These spacetimes describe finite-time collapse to a subextremal black hole containing a timelike s.p. curvature singularity, an extremal black hole containing such a singularity, and a horizonless configuration with a globally naked singularity, respectively. The dashed curves N3, N2, and N1 represent the corresponding matching hypersurfaces in panels (a), (b), and (c), respectively.

\section{Conclusion \label{sec:conclusion}}

We investigate Oppenheimer--Snyder-like collapse within the Markov--Mukhanov effective action framework, adopting the parameterization of the effective gravitational coupling given in Eq.~\eqref{eq:G_epsilon}. We find that scalar polynomial (s.p.) curvature singularities are generically avoided only for $\alpha > 1$, whereas they persist for $0 < \alpha < 1$. We therefore focus on $\alpha \ge 1$, including the marginal case $\alpha = 1$.

We first analyze the causal structure of collapsing FLRW solutions sourced by a perfect fluid with the bare equation of state $p = w \epsilon$. For $\alpha > 1$, s.p. curvature singularities are absent. For $\alpha = 1$ and $K = 0$, scalar polynomial curvature invariants diverge only in the infinite-proper-time limit, whereas for $K < 0$, an s.p. curvature singularity forms in finite proper time. The future null boundary requires separate consideration. For $K \le 0$, it is a parallelly propagated (p.p.) curvature singularity of non-s.p. type when $1 < \alpha < 1 + 2/[3(1+w)]$, and an s.p. curvature singularity when $\alpha = 1$. Thus, the absence of s.p. curvature singularities for $\alpha > 1$ does not necessarily ensure the absence of p.p. curvature singularities. For $\alpha \ge 1$ and $K > 0$, the FLRW spacetime instead undergoes periodic oscillations and remains free of curvature singularities.

We then construct Oppenheimer–Snyder-like collapse models by smoothly matching the FLRW interior to a static exterior across a hypersurface comoving with the interior fluid. This construction excludes any future null singularity of the FLRW spacetime from the retained interior region. For $\alpha > 1$ and $K < 0$, collapse reaches the regular center in finite comoving proper time, producing a regular black hole or a gravastar, depending on the mass. Both possess a de Sitter core. For $\alpha > 1$ and $K = 0$, the resulting configurations are likewise regular, but collapse continues for infinite comoving proper time. For $\alpha = 1$ and $K = 0$, collapse also continues indefinitely, and the matched spacetime remains regular at every finite comoving proper time. Unlike the $\alpha > 1$ case, however, it has no de Sitter core, and its central scalar polynomial curvature invariants grow without bound. For $\alpha = 1$ and $K < 0$, collapse produces a black hole containing a central timelike s.p. curvature singularity or a horizonless configuration with a globally naked singularity. For $\alpha \ge 1$ and $K > 0$, the matched spacetime is nonsingular and periodic in time, but never settles into a static configuration.

An important limitation of the present construction concerns the exterior region. We determine its metric by imposing smooth matching at the boundary, rather than by requiring it to satisfy the field equations derived from the Markov–Mukhanov action. Indeed, this action introduces no quantum corrections in vacuum and therefore cannot describe the quantum-corrected exterior used here. This limitation motivates the development of more comprehensive effective actions that incorporate quantum-gravitational corrections in both matter and vacuum regions. Constructing self-consistent collapse models within such frameworks and assessing their singularity-avoidance properties are important directions for future work.

\acknowledgments

TH is grateful to Akihiro Ishibashi, Tsutomu Kobayashi, Kota Ogasawara, Jos\'{e} M. M. Senovilla, Ryota Tomita, and Chul-Moon Yoo for helpful discussions. CMC would like to thank the Department of Physics and the Kobayashi--Maskawa Institute, Nagoya University, and the Department of Physics, Rikkyo University, for hospitality while part of this work was done.
TH was supported by JSPS KAKENHI Grant Number JP24K07027.
The work of CMC was supported by the National Science and Technology Council of the R.O.C. (Taiwan) under grant NSTC 115-2112-M-008-002. The work of R.M. was supported by the National Science and Technology Council of the R.O.C. (Taiwan) under the grant NSTC 113-2811-M-008-024.

\appendix

\section{Misner--Sharp mass and the velocity of trapping horizons \label{sec:MS}} 

\subsection{Misner--Sharp mass, null expansions and trapping horizons}

Here, we introduce the notion of trapping horizons following Ref.~\cite{Hayward:1993wb}.
For a spherically symmetric spacetime of the form $\mathcal{M}^4 = \mathcal{M}^2 \times S^2$, we introduce an orthonormal basis $\{u^A, n^A\}$ on $\mathcal{M}^2$ satisfying $u^{A} u_{A} = -1$, $n^{A} n_{A} = 1$ and $u^{A} n_{A} = 0$, where the capital Latin indices $A, B, C, \ldots$ are used for coordinates spanned on $\mathcal{M}^2$.
The metric on $\mathcal{M}^2$ can then be written as
$
g_{AB} = -u_{A} u_{B} + n_{A} n_{B}$.
In terms of this basis, the Misner--Sharp mass~\cite{Misner:1964je} takes the form
\begin{equation}
M = \frac{R}{2} \left[ 1 + (u^{A} \nabla_{A} R)^{2} - (n^{A} \nabla_{A} R)^{2} \right],
\label{eq:MS_udR_ndR}
\end{equation}
where $R$ denotes the areal radius. We further define the ingoing and outgoing null vectors $k^{A}$ and $l^{A}$ by 
\begin{equation}
k^{A} = \frac{u^{A} - n^{A}}{\sqrt{2}}, ~
l^{A} = \frac{u^{A} + n^{A}}{\sqrt{2}},
\end{equation}
which satisfy the normalization condition $k^{A} l_{A} = -1$.
The corresponding ingoing and outgoing null expansions are defined as
\begin{equation}
\theta_{-} = k^{A} \nabla_{A} R~~\mbox{and}~~ \theta_{+} = l^{A} \nabla_{A} R,
\end{equation}
respectively.
Using these quantities, the Misner--Sharp mass~\eqref{eq:MS_udR_ndR} can be rewritten as
\begin{equation}
M = \frac{R}{2} \left( 1 + 2 \theta_{-} \theta_{+} \right).
\label{eq:MS_nullexpansion}
\end{equation}

A round sphere is called a trapped, marginally trapped, or untrapped surface according to whether $\theta_{-} \theta_{+} > 0$, $\theta_{-} \theta_{+} = 0$, or $\theta_{-} \theta_{+} < 0$, respectively. Trapped surfaces are also classified as future or past trapped depending on whether $\theta_- + \theta_+$ is negative or positive. Similarly, marginally trapped surfaces are referred to as future, bifurcating, or past marginal surfaces when $\theta_- + \theta_+$ is negative, zero, or positive. A future (past) trapped region is a domain of spacetime where both expansions are negative (positive).

From the relation~\eqref{eq:MS_nullexpansion} for the Misner--Sharp mass, we immediately obtain $M > R/2$, $M = R/2$, and $M < R/2$ for the trapped, marginally trapped and untrapped surfaces, respectively. A trapping horizon is defined as a hypersurface foliated by marginally trapped surfaces. Therefore, 
\begin{equation}
R = 2 M.
\label{eq:trapping_horizon}
\end{equation}
is satisfied on the trapping horizon.

\subsection{Definition of horizon velocity and its application to the FLRW spacetime}

It is not so straightforward to locate trapping horizons in the Penrose diagrams. The following discussion, based on the analysis in~\cite{Helou:2016xyu}, provides a useful physical argument for how trapping horizons are embedded in the Penrose diagram. We formulate the discussion in the Misner--Sharp framework with a general diagonal 
form of the metric.
\begin{equation}
ds^{2} = -\mathrm{e}^{2 \nu} dt^{2} + \mathrm{e}^{2 \lambda} dr^{2} + R^{2}(t,r) d\Omega^{2}.
\end{equation} 
From Eq.~\eqref{eq:trapping_horizon}, the trapping horizon satisfies
\begin{equation}
\left. \frac{dr}{dt}\right|_{R=2M} = -\frac{\dot{R} - 2 \dot{M}}{R' - 2 M'},
\end{equation} 
where the dot and prime denote partial derivatives with respect to $t$ and $r$, respectively.
We introduce the velocity $v_{H}$ of the trapping horizon with respect to a comoving observer on a constant-$r$ worldline as
\begin{equation}
v_{H} := \left. \frac{\mathrm{e}^{\lambda} dr}{\mathrm{e}^{\nu} dt} \right|_{R=2M}.
\end{equation}
This is useful because it characterizes the causal nature of the trapping horizon. For $|v_H| > 1$, $|v_H| = 1$, and $|v_H| < 1$, the trapping horizon is spacelike, null, and timelike, respectively. Moreover, $v_H > 0$, $v_H = 0$, and $v_H < 0$ correspond to horizons moving outward, comoving, and moving inward in terms of the radial coordinate $r$ with respect to the comoving observer.

The Misner--Sharp mass in these coordinates is written as
\begin{equation}
M = \frac{R}2 \left( 1 - \mathrm{e}^{-2 \lambda} R'^2 + \mathrm{e}^{-2 \nu} \dot R^2 \right),
\end{equation}
while the Einstein equations in the Misner--Sharp formulation with a perfect fluid reduce to
\begin{eqnarray}
M' &=& 4 \pi G_N \rho R^2 R',
\\
\dot M &=& - 4 \pi G_N p R^2 \dot R,
\\
\dot R' &=& \dot R \nu' + R' \dot \lambda,
\end{eqnarray}
and the conservation law implies
\begin{equation}
p' = - ( \rho + p ) \nu'.
\end{equation}
If we want to apply this analysis to ASG, we only have to replace $\rho$ and $p$ with $\rho_{\rm eff}$ and $p_{\rm eff}$, respectively.

We note that the condition $R = 2M$ implies
\begin{equation}
\frac{\mathrm{e}^{2 \lambda} \dot{R}^{2}}{\mathrm{e}^{2 \nu} R'^{2}} = 1.
\end{equation}
Using the above equation together with the Einstein equations, we obtain
\begin{equation}
v_{H} = \varsigma_{\dot{R}} \varsigma_{R'} \frac{8 \pi p R^{2} + 1}{8 \pi \rho R^{2} - 1},
\label{eq:vHgeneral}
\end{equation}
where $\varsigma_X$ denotes the sign of $X$. In general, no further simplification is possible without specifying the spacetime geometry.

However, in FLRW spacetime, the expression above simplifies considerably. From the metric~\eqref{eq:FLRW}, we have
$
t = \tau$, $r=\chi$, $\mathrm{e}^{2\nu} = 1$, $\mathrm{e}^{2\lambda} = a^{2}$, and $R = a \Sigma_{K}(\chi)$. 
Furthermore, the condition $R = 2 M$ immediately implies
$
8 \pi G_N \rho R^{2} = 3$.
This greatly simplifies Eq.~\eqref{eq:vHgeneral} to
\begin{equation}
v_{H} = \varsigma_{H} \varsigma_{\Sigma_{K}'} \frac{ 1 + 3 w}{2},
\label{eq:vHGR}
\end{equation}
where $w=p/\rho$ is not assumed to be constant.
Therefore, a trapping horizon is timelike, null, and spacelike for $-1 < w < 1/3$, ($w = -1$ or $w = 1/3$), and ($w < -1$ or $w > 1/3$), respectively.
The sign of $v_{H}$ depends not only on $w$ but also on the signs of $H$ and $\Sigma_{K}'$.
Applying this discussion to ASG, Eq.~\eqref{eq:vHGR} transforms to Eq.~\eqref{eq:vH} by replacing $w$ with $w_{\rm eff}$.

\section{Junction conditions in spherical symmetry \label{sec:junction}}

\subsection{Junction hypersurface}

In this section, we implement the matching between the interior and exterior regions following Refs.~\cite{Poisson:2009pwt, Fayos:1996gw, Nakao:1992}.
We use the coordinates $x^{\alpha}$ for the four-dimensional spacetime ${\cal M}$ and $y^{a}$ for the three-dimensional timelike or spacelike hypersurface $\Sigma$. The hypersurface $\Sigma$ is specified by the constraint $\ell(x^{\alpha}) = 0$. The unit normal vector $n^{\alpha}$ to $\Sigma$ is defined 
\begin{equation}
n_{\alpha} = \frac{\varepsilon \partial_{\alpha} \ell}{\sqrt{\varepsilon \partial_{\alpha} \ell \partial^{\alpha} \ell}}, 
\label{eq:unit_normal}
\end{equation}
where $\varepsilon:=n^{\alpha} n_{\alpha} = +1$ and $-1$ correspond to spacelike and timelike hypersurfaces, respectively. 
The factor $\varepsilon$ in the denominator on the right-hand side of Eq.~\eqref{eq:unit_normal} ensures $n^{\alpha} \ell_{,\alpha} > 0$.
The induced metric $h_{ab}$ and the extrinsic curvature $K_{ab}$ on $\Sigma$ are given by 
\begin{equation}
h_{ab} = g_{\alpha\beta} e^{\alpha}_{a} e^{\beta}_{b}, ~
K_{ab} = n_{(\alpha;\beta)} e^{\alpha}_{a} e^{\beta}_{b}; ~ e^{\alpha}_{a} := \frac{\partial x^{\alpha}}{\partial y^{a}}.
\end{equation}
The spacetime $\mathcal{M}$ is divided into interior and exterior regions, denoted by $\mathcal{M}^-$ and $\mathcal{M}^+$, respectively. Moreover, capital Latin indices $A, B, C, \ldots$ are used for the temporal and radial coordinates.

\subsection{First junction condition}

For the interior region $\mathcal{M}^-$ with metric~\eqref{eq:FLRW}, the junction hypersurface $\Sigma$ is defined by the constraint $\ell = \chi - \chi_b = 0$.
The intrinsic coordinates on the hypersurface are chosen as $y^a = (\tau, \theta, \phi)$.
The corresponding unit normal vector $(n^-)_\alpha$ and projection operators $(e^-)^\alpha_a$ are straightforwardly obtained as
\begin{equation}
(n^{-})_{\alpha}  = a (0, 1, 0, 0), ~
(u^{-})^{\alpha} = (e^-)^{\alpha}_{0} = (1, 0, 0, 0), ~
(e^-)^{\alpha}_{2} = (0, 0, 1, 0), ~
(e^-)^{\alpha}_{3} = (0, 0, 0, 1). \label{eq:basis-} 
\end{equation}
The induced metric $(h^{-})_{ab}$ on $\Sigma$ is
\begin{equation}
(h^{-})_{ab} = \mbox{diag} \left( -1, (a \Sigma_{Kb})^{2},(a \Sigma_{Kb})^{2} \sin^{2}\theta \right),
\end{equation}
where $Q_{b}:=Q|_{\chi=\chi_{b}}$ for a function $Q$.

For the exterior region $\mathcal{M}^+$, we consider the metric
\begin{equation}
ds^{2} = -g(v, r) \bar{g}(v,r) dv^{2} + 2 g(v,r) dvdr + r^{2} d\Omega^{2},
\label{eq:exterior_metric'}
\end{equation}
which is the general spherically symmetric metric in Eddington--Finkelstein coordinates
but includes Eq.~\eqref{eq:exterior_metric} as a special case.
The condition for a marginally trapped surface implies $\bar{g} = 0$, and therefore the trapping horizons are located at the zeros of $\bar g$.
The junction hypersurface $\Sigma$ is parameterized by $v = V_b(\tau), \, r = R_b(\tau)$, where $\tau$ denotes the proper time along $\Sigma$.
The corresponding tangent vector and projection operators are
\begin{equation}
(u^{+})^{\alpha} = \sigma_u (e^+)^{\alpha}_{0},~
(e^+)^{\alpha}_{0} = (\dot{V}_{b}, \dot{R}_{b}, 0, 0),~
(e^+)^{\alpha}_{2} = (0,0,1,0),~
(e^+)^{\alpha}_{3} = (0,0,0,1), 
\label{eq:basis+}
\end{equation}
where an overdot denotes differentiation with respect to $\tau$. The unit normal vector is determined, up to a normalization factor $\sigma_n$, by the orthogonality condition $(n^+)_\alpha (u^+)^\alpha = 0$, which gives
\begin{equation}
(n^{+})_{\alpha} = \sigma_{n} g (-\dot{R}_{b}, \dot{V}_{b}, 0, 0).
\label{eq:basis+1}
\end{equation}
The normalization condition for $(n^+)_{\alpha}$ then implies
\begin{equation}
1 = - \sigma_{n}^{2} (-g \bar{g} \dot{V}_{b}^{2} + 2 g \dot{V}_{b} \dot{R}_{b}).
\end{equation}
Similarly, the normalization of $(u^+)^\alpha$ yields $\sigma_u^2 = \sigma_n^2$. The induced metric on $\Sigma$ is therefore  
\begin{equation}
(h^{+})_{ab} = \mbox{diag} (-g \bar{g} \dot{V}_{b}^{2} + 2 g \dot{V}_{b} \dot{R}_{b}, R_{b}^{2}, R_{b}^2 \sin^{2}\theta).
\end{equation}

The continuity of the first fundamental form, $[h_{ab}] = 0$, requires
\begin{eqnarray}
-1 &=& -g \bar{g} \dot{V}_{b}^{2} + 2 g \dot{V}_{b} \dot{R}_{b}, \label{eq:proper_time}
\\
a \Sigma_{Kb} &=& R_{b}. \label{eq:1st_junction}
\end{eqnarray}
Then, Eq.~\eqref{eq:proper_time} fixes the normalization constant to 
\begin{equation}
\sigma_{n}^{2}=\sigma_{u}^{2}=1
\label{eq:N=pmG}
\end{equation}
In the following, we choose $\sigma_u = 1$ while keeping both possible signs for $\sigma_n$.

\subsection{Second junction condition}

The nonvanishing components of the extrinsic curvature $(K^{-})_{ab}$ on $\Sigma$ are given by
\begin{eqnarray}
(K^{-})_{22} = a \Sigma_{Kb} \Sigma_{Kb}', ~ (K^{-})_{33} = a \Sigma_{Kb} \Sigma_{Kb}' \sin^{2}\theta,
\end{eqnarray}
where the prime denotes differentiation with respect to the argument.
Using the relations $(n^+)_\alpha (e^+)^\alpha_0 = 0$ and $(n^+)^\alpha (n^+)_\alpha = 1$, one finds the $(00)$-component of the extrinsic curvature
\begin{equation}
(K^+)_{00} = (n^+)_{(\alpha;\beta)} (e^+)^{\alpha}_{0} (e^+)^{\beta}_{0} = - (n^+)_{\alpha} (e^+)^{\beta}_{0} (e^+)^{\alpha}_{0;\beta}.
\end{equation}
Since $(K^-)_{00} = 0$, continuity of the second fundamental form requires $(K^+)_{00} = 0$, implying that $(u^+)^\alpha = (e^+)^\alpha_0$ is a geodesic tangent vector, i.e.,
\begin{equation}
(u^+)^{\beta} (u^+)^{\alpha}_{;\beta} = 0.
\label{eq:geodesic}
\end{equation}
The remaining nonvanishing components of the extrinsic curvature are calculated to give
\begin{eqnarray}
(K^{+})_{22} = \sigma_{n} R_b (\bar{g} \dot{V}_{b} - \dot{R}_{b}),\quad  
(K^{+})_{33} = \sigma_{n} R_b (\bar{g} \dot{V}_{b} - \dot{R}_{b}) \sin^{2}\theta.
\end{eqnarray}
The continuity of the second fundamental form, $[K_{ab}] = 0$, 
thus requires 
\begin{eqnarray}
a \Sigma_{Kb} \Sigma_{Kb}' = \sigma_{n} R_b (\bar{g} \dot{V}_{b} - \dot{R}_{b}).
\label{eq:2nd_junction}
\end{eqnarray}
Using Eq.~\eqref{eq:1st_junction}, this expression simplifies to
\begin{equation}
\Sigma_{Kb}' = \sigma_{n}(\bar{g} \dot{V}_{b} - \dot{R}_{b}).
\label{eq:mSigmaK'}
\end{equation}
In summary, the continuity of the first and second fundamental forms yields the four matching conditions~\eqref{eq:proper_time}, \eqref{eq:1st_junction}, \eqref{eq:geodesic}, 
and~\eqref{eq:mSigmaK'}.

\subsection{Continuity in the Misner--Sharp mass and null expansions}

Noting that the unit normal vectors in the interior and exterior regions are given by
\begin{eqnarray}
(n^{-})^{\alpha} = (0, a^{-1}, 0, 0), ~ 
(n^{+})^{\alpha} = \sigma_{n} (-\dot{R}_{b}, \bar{g} \dot{V}_{b} - \dot{R}_{b}, 0, 0),
\end{eqnarray}
and that the corresponding areal radii are $R^- = a(\tau) \Sigma_K(\chi)$ and $R^+ = r$, Eq.~\eqref{eq:mSigmaK'} can be rewritten in a more physically transparent form:
\begin{equation}
(n^-)^A \nabla_A R^- \Big|_\Sigma = (n^+)^A \nabla_A R^+ \Big|_\Sigma.
\label{eq:sigma_n}
\end{equation}
This relation shows that the normal derivative of the areal radius must be continuous across the matching hypersurface $\Sigma$. Consequently, Eq.~\eqref{eq:mSigmaK'}, or equivalently Eq.~\eqref{eq:sigma_n}, determines the sign of $\sigma_n$.

Differentiating Eq.~\eqref{eq:1st_junction} along the hypersurface with respect to the proper time $\tau$, one obtains
\begin{equation}
\dot{a} \Sigma_{Kb} = \dot{R}_{b}.
\end{equation}
This condition can be equivalently expressed as
\begin{equation}
(u^-)^A \nabla_A R^- \Big|_\Sigma = (u^+)^A \nabla_A R^+ \Big|_\Sigma.
\end{equation} 
Therefore, the areal radius $R$, together with its tangential and normal derivatives, $u^A \nabla_A R$ and $n^A \nabla_A R$, is continuous across the hypersurface $\Sigma$. As a consequence, the Misner--Sharp mass is also continuous at the junction:
\begin{equation}
M^{-}_{b} = M^{+}_{b}.
\end{equation}

The basis vectors $u^\alpha$ and $n^\alpha$ can be extended away from the junction hypersurface according to Eqs.~\eqref{eq:basis-}, \eqref{eq:basis+}, and~\eqref{eq:basis+1}. Since $R$, $u^A \nabla_A R$, and $n^A \nabla_A R$ are continuous across $\Sigma$, it follows that the ingoing and outgoing null expansions $\theta_\pm$ are likewise continuous on the matching hypersurface. Thus, trapped regions and trapping horizons are continuously connected across the matching hypersurface.

\section{Drawing the Penrose diagrams of the FLRW spacetimes \label{sec:PDFLRW}}

\subsection{Conformal completion}

The conformal completion of the FLRW spacetime is discussed in detail in Ref.~\cite{Harada:2018ikn, Harada:2021yul}. We summarize it below.
The FLRW spacetime described by the metric~\eqref{eq:FLRW} is conformally isometric to a part of the Einstein static universe.
To analyze this part, it is important to specify the domains of the conformal time $\eta$ and the radial coordinate $\chi$, where $d\eta = d\tau/a$. For $K = 0$, if the domain is $-\infty < \eta < \infty$ and $0 \le \chi < \infty$, the FLRW region described by Eq.~\eqref{eq:FLRW} is isometric to a right isosceles triangle with a long vertical side. This is also the case for $K < 0$. On the other hand, for $K > 0$, the spacetime is manifestly conformally isometric to the Einstein static universe.
To explore the causal nature of the conformal boundaries, we need to examine the affine length to them along timelike and null geodesics. The affine length of the timelike comoving geodesics is measured by the proper time $\tau$, while the affine parameter $\lambda$ of the radial null geodesics satisfies
\begin{equation}
d\lambda \propto a^{2} d\eta = a d\tau.
\end{equation}
In the following, we will focus on $\alpha \ge 1$ and $K \le 0$.

\subsection{Past boundaries}

For the infinite past of the collapsing FLRW spacetime, we have
\begin{equation}
a \propto (-\tau)^{2/[3(1+w)]},
~\mbox{and}~
\eta \propto - (-\tau)^{(1+3w)/[3(1+w)]},
\end{equation}
for $K = 0$, while
\begin{equation}
a \simeq -\sqrt{-K} \, \tau, ~ \mbox{and} ~ \eta \simeq -\frac{1}{\sqrt{-K}} \ln(-\tau),
\end{equation}
for $K < 0$. Therefore, we can take $\eta \to -\infty$ at the past boundary, which consists of past timelike infinity at the bottom vertex and past null infinity as the past null boundary. Note that we assume $w > -1/3$. In short, the past boundaries of the FLRW spacetime in ASG are the same as those in classical GR, since $w_{\rm eff}$ approaches $w$ in this limit.

\subsection{Future boundaries}

In the analysis below, we will see that for $\alpha \ge 1$ and $K \le 0$, the domain of $\eta$ is $-\infty < \eta < \infty$, which implies that the Penrose diagram is a right isosceles triangle with a long vertical side.
We discuss the causal nature of the future boundaries separately for $\alpha > 1$ and $\alpha = 1$.

\subsubsection{$\alpha>1$ case}

For $\alpha > 1$ and $K = 0$, since we have
\begin{equation}
a \propto \mathrm{e}^{-\sqrt{\Lambda_{*}/3} \, \tau},
\end{equation}
we have $\eta \to \infty$ as $\tau \to \infty$. Thus, the top vertex of the triangle is future timelike infinity.
However, the future null boundary $\eta = \chi = \infty$ occurs at a finite affine parameter, because the affine length of future-directed radial null geodesics is finite as $\eta \to \infty$. Since both $\epsilon_{\rm eff}$ and $p_{\rm eff}$ remain finite in the approach to the future null boundary, it is not an s.p. curvature singularity. However, it is nontrivial whether this future null boundary is a p.p. curvature singularity.
We can recast $\epsilon_{\rm eff} + p_{\rm eff}$ in the form
\begin{eqnarray}
\epsilon_{\rm eff} + p_{\rm eff} = n \frac{d\epsilon_{\rm eff}}{dn}  = n \frac{d\epsilon}{dn} \frac{d\epsilon_{\rm eff}}{d\epsilon} 
= (\epsilon + p) \frac{G(\epsilon)}{G_{N}} = (1 + w) \frac{\epsilon}{1 + \tilde{\omega}(G_{N}^{2} \epsilon)^{\alpha}}.
\label{eq:eeff+peff}
\end{eqnarray}
Thus, in the limit $a \to 0$, this is proportional to $(1 + w) \, \epsilon^{1 - \alpha} \propto a^{3 (1 + w) (\alpha - 1)}$ for $\alpha \ge 1$. Note that if and only if either $(\epsilon_{\rm eff} + p_{\rm eff}) a^{2}$ or $(\epsilon_{\rm eff} + p_{\rm eff}) a^{-2}$ is unbounded while $\rho_{\rm eff}$ and $p_{\rm eff}$ remain bounded along the incomplete null geodesic, it corresponds to a p.p.\ but non-s.p.\ curvature singularity~\cite{Harada:2021yul, Nomura:2021lzz}.
Therefore, if $1 < \alpha < 1 + 2/[3(1+w)]$, the future null boundary is a non-s.p.\ curvature singularity, whereas if $\alpha \ge 1 + 2/[3(1+w)]$, it is not a p.p.\ curvature singularity.

For $\alpha > 1$ and $K < 0$, the scale factor $a$ approaches $0$ at a finite time $\tau_{s}$ and we have 
\begin{equation}
a \approx \sqrt{-K}(\tau_{s} - \tau),
\end{equation} 
and so $\eta \to \infty$ in the limit $\tau \to \tau_{s}$. Thus, the top vertex of the triangle is not timelike infinity but a regular finite point.
Again, the future null boundary $\eta = \chi = \infty$ occurs at a finite affine parameter, because the affine length of radial null geodesics is finite in the same limit $\eta \to \infty$, and thus radial null geodesics are future-incomplete. As in the previous case, Eq.~\eqref{eq:eeff+peff} implies that if $1 < \alpha < 1 + 2/[3(1+w)]$, the future null boundary is a non-s.p.\ curvature singularity, whereas if $\alpha \ge 1 + 2/[3(1+w)]$, it is not a p.p.\ curvature singularity.

\subsubsection{$\alpha = 1$ case}

For $\alpha = 1$ and $K = 0$, we have the solution
\begin{equation}
a \propto \mathrm{e}^{-2 \pi (1+w) \tilde{\omega}^{-1} G_{N}^{-1} \tau^{2}},
\end{equation}
in the limit $\tau \to \infty$, and hence $\eta \to \infty$ as $\tau \to \infty$.
Thus, the top vertex is future timelike infinity.
Again, the future null boundary $\eta = \chi = \infty$ occurs at a finite affine parameter, because the affine length of future-directed radial null geodesics is finite as $\eta \to \infty$. Since both $\epsilon_{\rm eff}$ and $p_{\rm eff}$ are unbounded along the null geodesics, the future null boundary corresponds to an s.p.\ curvature singularity.

For $\alpha = 1$ and $K < 0$, we have
\begin{equation}
a \approx \sqrt{-K}(\tau_{s} - \tau),
\end{equation}
in the limit $\tau \to \tau_{s}$, and hence $\eta \to \infty$ as $\tau \to \tau_{s}$. In this limit, $\epsilon_{\rm eff} \to \infty$ and $p_{\rm eff} \to \infty$.
Thus, the top vertex is not future timelike infinity but an s.p.\ curvature singularity.
The affine length of future-directed radial null geodesics is finite in the approach to the future null boundary. Since both $\epsilon_{\rm eff}$ and $p_{\rm eff}$ are unbounded along the null geodesics, the future null boundary corresponds to an s.p.\ curvature singularity.

\section{Penrose diagrams for $\alpha \ge 1$ and $K > 0$ \label{sec:positiveK}}

\begin{figure}
\begin{center}
\begin{tabular}{cccc}
\includegraphics[width=0.18\textwidth]{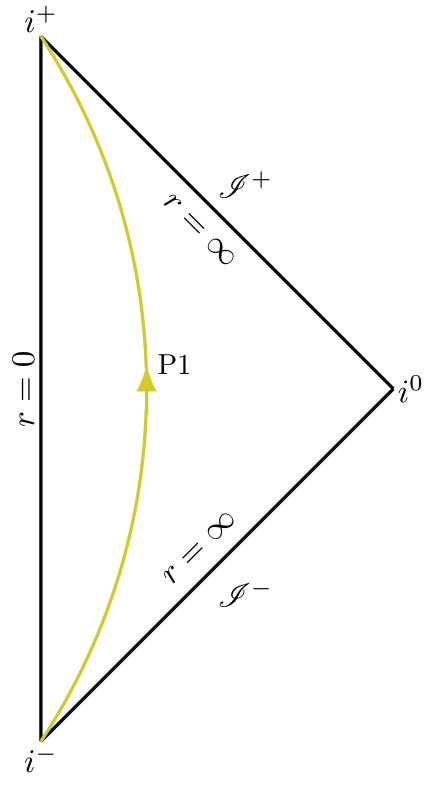}
&
\includegraphics[width=0.25\textwidth]{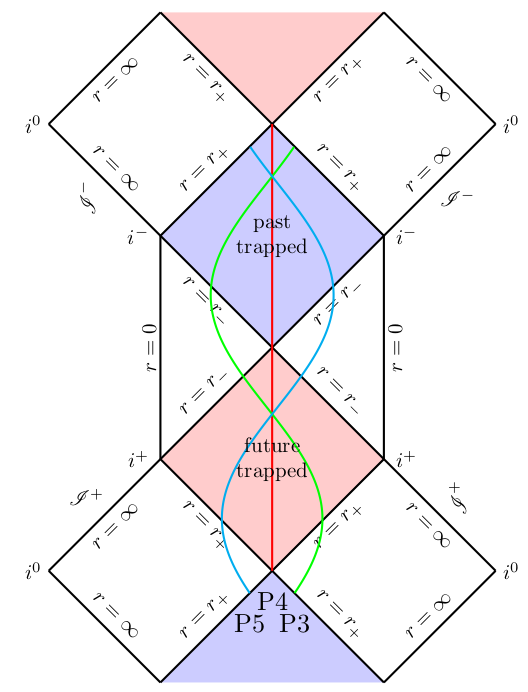}
& 
\includegraphics[width=0.28\textwidth]{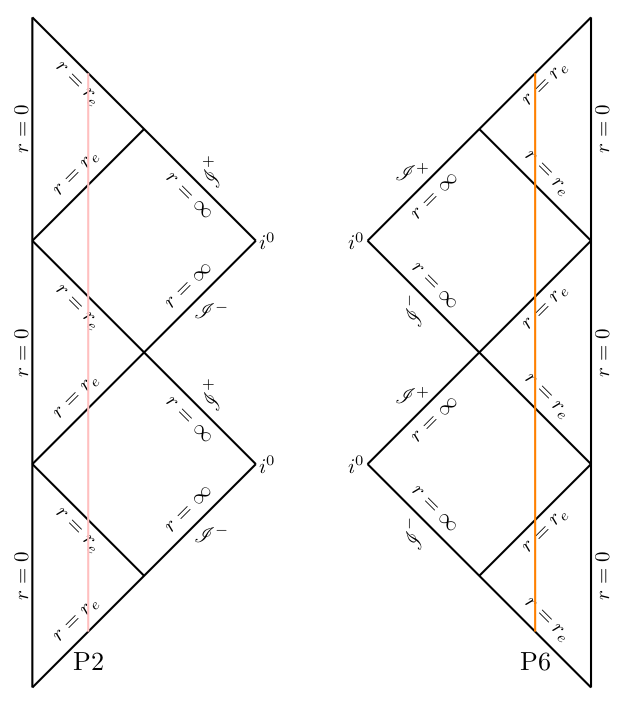}
&
\includegraphics[width=0.18\textwidth]{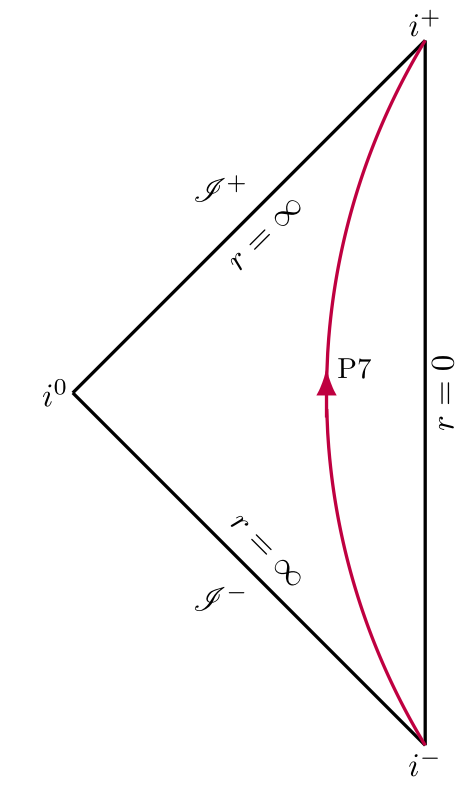}
\end{tabular}
\end{center}
\caption{Penrose diagrams of the maximally extended spacetimes of the exterior static regions for $M > M_{c}$ (left) and $M = M_{c}$ (middle and right), together with boundary surfaces for $K > 0$.
The center $r = 0$ is regular for $\alpha > 1$ but is singular for $\alpha = 1$.
The center $r=0$ is regular for $\alpha>1$ but singularity for $\alpha=1$.
\label{fg:Penrose_exterior_Kp}}
\end{figure}

Here, we briefly discuss the Penrose diagrams for $\alpha \ge 1$ and $K > 0$.
The method adopted here is the same as in the case $K \le 0$.
The Penrose diagram of the FLRW spacetime for $K > 0$ is shown in Fig.~\ref{fg:FLRW_interior_ASG}(c), where selected comoving geodesics are labeled P1--P7.
The exterior metric is the same as for $K \le 0$.
We present the corresponding exterior diagrams in Fig.~\ref{fg:Penrose_exterior_Kp}, where the trajectories of the comoving geodesics are labeled P1--P7.

\begin{figure}
\begin{center}
\begin{tabular}{cccc}
(a)\includegraphics[height=0.22\textheight]{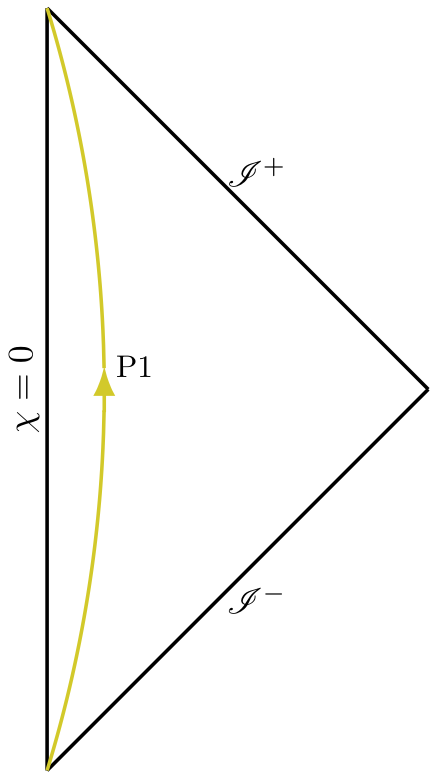}
& 
(b)\includegraphics[width=0.22\textwidth]{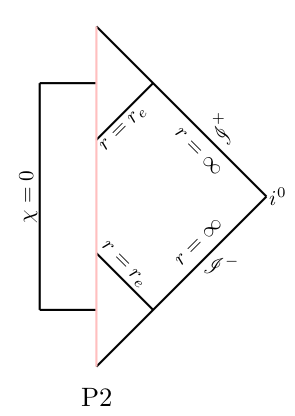}
& 
(c)\includegraphics[width=0.2\textwidth]{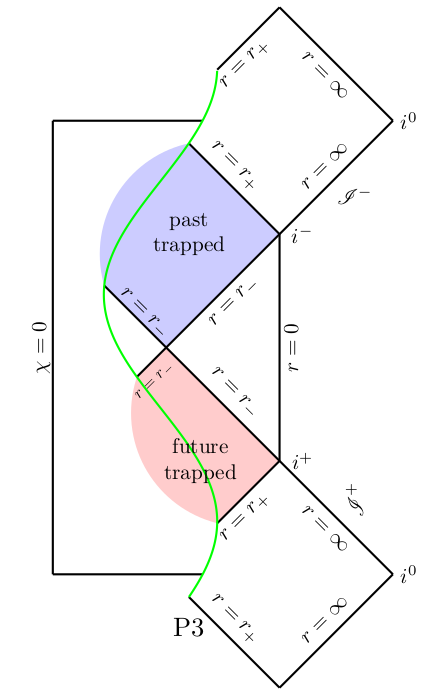}
& 
(d)\includegraphics[width=0.2\textwidth]{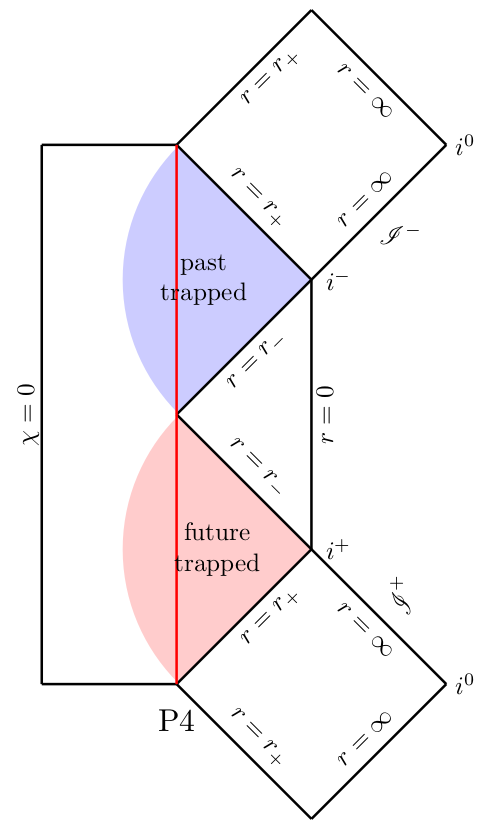} 
\\
(e)\includegraphics[width=0.22\textwidth]{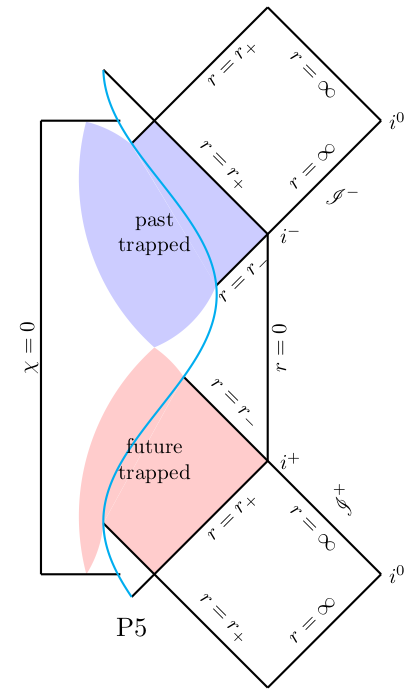}
&
(f)\includegraphics[width=0.24\textwidth]{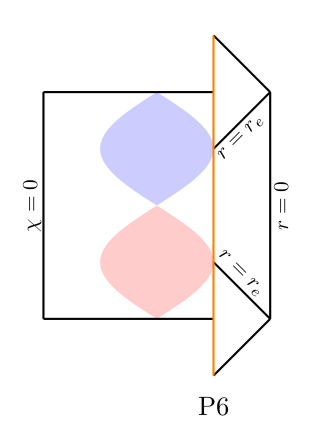}
&
(g)\includegraphics[height=0.24\textheight]{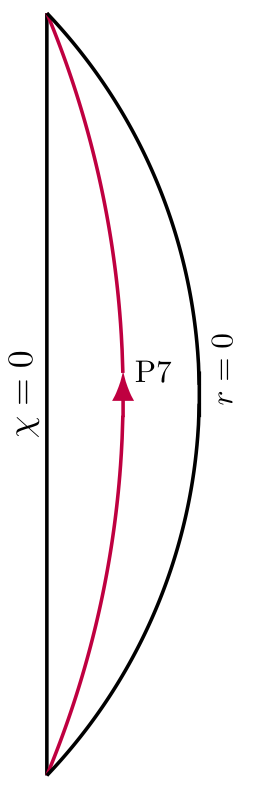}&
\end{tabular}
\end{center}
\caption{Penrose diagrams for $\alpha > 1$ and $K > 0$, assuming initial collapse, where $r = 0$ is a regular center. Infinitely many trapped regions in the interior in the last panel are omitted. The regular center at $r = 0$ is replaced by a timelike singularity for $\alpha = 1$.
\label{fg:Bounced_RBH_formation}}
\end{figure}

We then cut and paste the interior FLRW region and the exterior static region along the matching surface. We plot all seven cases in Fig.~\ref{fg:Bounced_RBH_formation}.
All these models contain an eternally oscillating interior, but their global causal structures describe physically distinct spacetimes. Some configurations are highly unusual, and their physical relevance remains uncertain. They can be classified as follows: (a) an oscillating star; (b) periodic transitions between an oscillating star and an extremal black hole--white hole configuration; (c) periodic transitions between an oscillating star and a subextremal black hole--white hole configuration; (d) and (e) an eternal subextremal black hole with an oscillating interior behind the event horizon; (f) a closed universe with an oscillating interior bounded by extremal Killing horizons in the static exterior; and (g) a closed universe with an oscillating interior and a static exterior containing no Killing horizons. For panels (c)--(g), the center $r = 0$ of the exterior geometry is regular for $\alpha > 1$, but is a timelike s.p.\ curvature singularity for $\alpha = 1$.

\bibliographystyle{apsrev4-1}
\bibliography{ref}

\end{document}